%% file: main_preprint.tex
\ifdefined\pdfoutput\pdfoutput=1\fi

\documentclass[twocolumn, switch]{article} %
\usepackage[bottom]{footmisc} %
\usepackage{preprint}

\input{preamble}

\usepackage[toc, page, title]{appendix}

\usepackage[colorlinks = true,
            linkcolor = black,
            urlcolor  = DodgerBlue4,
            citecolor = DodgerBlue4,
            anchorcolor = black]{hyperref}	%

\usepackage{tocloft}

\usepackage{stfloats}
\usepackage{afterpage}

\usepackage[style = apa, backend = biber]{biblatex}
\AtEveryBibitem{%
  \clearfield{note}%
}

\AtBeginEnvironment{table}{\raggedright}
\AtBeginEnvironment{table*}{\raggedright}

\usepackage{newfloat}
\DeclareFloatingEnvironment[name={Supplementary Figure}]{suppfigure}
\usepackage{sidecap}
\sidecaptionvpos{figure}{c}

\usepackage{titlesec}
\titlespacing\section{0pt}{12pt plus 3pt minus 3pt}{1pt plus 1pt minus 1pt}
\titlespacing\subsection{0pt}{10pt plus 3pt minus 3pt}{1pt plus 1pt minus 1pt}
\titlespacing\subsubsection{0pt}{8pt plus 3pt minus 3pt}{1pt plus 1pt minus 1pt}

\usepackage{tikz,xcolor,hyperref}

\definecolor{lime}{HTML}{A6CE39}
\DeclareRobustCommand{\orcidicon}{
	\begin{tikzpicture}
	\draw[lime, fill=lime] (0,0)
	circle [radius=0.16]
	node[white] {{\fontfamily{qag}\selectfont \tiny ID}};
	\draw[white, fill=white] (-0.0625,0.095)
	circle [radius=0.007];
	\end{tikzpicture}
	\hspace{-2mm}
}
\foreach \x in {A, ..., Z}{\expandafter\xdef\csname orcid\x\endcsname{\noexpand\href{https://orcid.org/\csname orcidauthor\x\endcsname}
			{\noexpand\orcidicon}}
}

\title{{\fontsize{18pt}{18pt}\selectfont \papertitle}} %

\usepackage{xwatermark}
\newwatermark[firstpage,color=gray!90,angle=0,scale=0.28, xpos=0in,ypos=-5.2in]{*correspondence: \texttt{quinten.dewettinck@kuleuven.be}}

\usepackage{authblk}

\author[1\thanks{\tt{quinten.dewettinck@kuleuven.be}}]{Quinten De Wettinck} 

\affil[1]{Department of Economics, KU Leuven, Belgium}

\begin{document}
\begin{filecontents*}{tables/latex_vars.txt}
"variable","value"
"n_countries","144"
"n_products","1045"
"n_years","35"
"tot_exp_c_threshold","1 billion"
"tot_exp_p_threshold","500 million"
"sample_selection_year","2022"
"pop_tot_threshold","1 million"
"co2_oecd_year1","1750"
"co2_oecd_yearT","2023"
"crossfit_n_folds","3"
"crossfit_n_reps","5"
"sample_pop_share","96"
"sample_exp_share","91"
"pct_E_cp_0","22.94"
"pct_E_cp_NA","5.30"
"rmse_lowest","2.295"
"cor_pci_wavg","0.688"
"cor_pci_dml","0.082"
"cor_pci_wavg_pval","< 0.01"
"cor_pci_dml_pval","< 0.01"
"D_cp_mean_cor","0.67"
"standp_asinh_E_cp_mean_cor","0.66"
"pct_standp_asinh_E_cp_cor_plus70_zasinh","47"
"n_products_sato","1028"
"n_products_estimated","129"
"product_characteristics_vs_standard_errors_learner_name","Ridge"
"product_characteristics_vs_standard_errors_export_year","2022"
"ctrl_spec_semi_synthetic_outcome_mean_absolute_deviation","0.332"
"ctrl_spec_semi_synthetic_outcome_spearman_correlation","0.970"
"ctrl_spec_semi_synthetic_outcome_median_standard_error","0.0582"
"ctrl_spec_semi_synthetic_outcome_spearman_correlation_p_value","< 0.01"
"ctrl_spec_semi_synthetic_outcome_wavg_spearman_correlation","-0.264"
"ctrl_spec_semi_synthetic_outcome_wavg_spearman_correlation_p_value","< 0.01"
"n_products_in_granular_sato_product_subsample","129"
"spearman_vs_noise_noise_ci_level","0.95"
"ols_benchmark_spearman_corr","0.088"
"ols_benchmark_spearman_corr_p_value","= 0.3228"
"ridge_benchmark_spearman_corr","0.423"
"ridge_benchmark_spearman_corr_p_value","< 0.01"
"lightgbm_benchmark_spearman_corr","0.463"
"lightgbm_benchmark_spearman_corr_p_value","< 0.01"
"n_synthetic_noise_runs","eight"
"n_monte_carlo_draws","10"
"n_monte_carlo_noise_levels","seven"
"mc_noise_ladder_relative_deviation_kappa_0pct","0"
"mc_noise_ladder_spearman_kappa_0pct","1.00"
"mc_noise_ladder_relative_deviation_kappa_0_1pct","6"
"mc_noise_ladder_spearman_kappa_0_1pct","0.89"
"mc_noise_ladder_relative_deviation_kappa_1pct","113"
"mc_noise_ladder_spearman_kappa_1pct","0.43"
"mc_noise_ladder_relative_deviation_kappa_10pct","1{,}285"
"mc_noise_ladder_spearman_kappa_10pct","0.32"
"mc_noise_ladder_relative_deviation_kappa_100pct","1{,}706"
"mc_noise_ladder_spearman_kappa_100pct","0.36"
"mc_noise_ladder_relative_deviation_kappa_1000pct","7{,}797"
"mc_noise_ladder_spearman_kappa_1000pct","0.20"
"mc_noise_ladder_relative_deviation_kappa_10000pct","77{,}319"
"mc_noise_ladder_spearman_kappa_10000pct","0.11"
"pct_sig_products","24"
"n_crossfit_folds_main","5"
"n_crossfit_reps_main","5"
"export_unit_value_outlier_factor","5"
"wavg_per_kg_benchmark_spearman_corr","0.199"
"wavg_per_kg_benchmark_spearman_corr_p_value","= 0.0234"
"wavg_gdp_benchmark_spearman_corr","-0.041"
"wavg_gdp_benchmark_spearman_corr_p_value","= 0.6418"
"pdml_main_sample_year1","1995"
"pdml_main_sample_yearT","2022"
"pdml_main_n_hs4_controls","1044"
"n_sitc3_sato_products","1019"
"n_sig_products_sig_lvl","5"
"pct_sig_products_bh","12"
"n_sig_products_bh_fdr","5"
"sig_products_sig_lvl","5"
"sig_products_bh_fdr","5"
"D_cp_cor_treshold","0.70"
"pct_D_cp_cor_above_treshold","51"
\end{filecontents*}

\twocolumn[ %
  \begin{@twocolumnfalse} %

\maketitle

\begin{abstract}
    \input{abstract}
\end{abstract}

\vspace{0.15cm}
\keywords{\joinlist{\paperkeywords}{\and}} %
{\def\keywordname{{\bfseries\emph{JEL Classification}}}\keywords{\joinlist{\paperjel}{\and}}} %

\vspace{0.5em}
\noindent\rule{\textwidth}{0.4pt}

\vspace{0.35cm}
\vspace{0.35cm}

  \end{@twocolumnfalse} %
] %

\setcounter{footnote}{0}
\input{corpus.tex}

\section*{Acknowledgements}

\input{acknowledgements}

\section*{Data and Code}

\datastatement \ \codestatement

\printbibliography

\clearpage
\onecolumn
\begin{appendices}
\counterwithin*{figure}{section}
\counterwithin*{table}{section}
\renewcommand{\thefigure}{\thesection\arabic{figure}}
\renewcommand{\thetable}{\thesection\arabic{table}}

\input{appendix}
\end{appendices}

\end{document}

%% file: preamble.tex
\newcommand{\papertitle}{From National Outcomes to Product-Level Indicators: Debiased Machine Learning with International Trade Data}

\newcommand{\codestatement}{The code to reproduce all results will be made available at 
\url{https://github.com/quintendewettinck/pdml}.}

\newcommand{\datastatement}{This study uses publicly available third-party data: bilateral trade flows from CEPII BACI \parencite{Gaulier.Zignago2010}, World Development Indicators \parencite{TheWorldBank2026}, CO$_2$ emissions from the Global Carbon Budget \parencite{Friedlingstein.etal2025}, energy data \parencite{EnergyInstitute.etal2026}, and the product emission benchmark of \textcite{Sato2014}. The processed data supporting the findings will be made available at \url{https://doi.org/10.5281/zenodo.24781902}.}

\newcommand{\paperkeywords}{Double/Debiased Machine Learning; International Trade; Product-Level Indicators; Emissions}
\newcommand{\paperjel}{C14; C23; C55; F18; Q56}
\ExplSyntaxOn
\NewDocumentCommand{\joinlist}{mm}{\seq_set_split:NnV \l_tmpa_seq {;} #1 \seq_use:Nn \l_tmpa_seq {#2}} %
\ExplSyntaxOff

\makeatletter
\newcommand{\colfigwidth}[2]{\if@twocolumn #1\else #2\fi}
\makeatother

\usepackage{amsmath, amsthm, amssymb, amsfonts}
\usepackage{bm} %
\usepackage{pifont} %

\usepackage{iftex}
\ifTUTeX
  \usepackage{unicode-math}
\else
  \usepackage[T1]{fontenc}
  \usepackage{lmodern}
  \newcommand{\symbfit}[1]{\bm{#1}}
\fi
\DeclareMathAlphabet{\mathbb}{U}{msb}{m}{n} %

\ExplSyntaxOn
\NewDocumentCommand \kernedmathrm { m }
  { \str_if_eq:nnTF {#1} {WAVG} { \textnormal{#1} } { \origmathrm{#1} } }
\ExplSyntaxOff

\AddToHook{begindocument/end}{%
  \NewCommandCopy\origmathrm\mathrm
  \RenewCommandCopy\mathrm\kernedmathrm
}

\usepackage[svgnames,x11names,table]{xcolor} %
\definecolor{kuleuven}{RGB}{29,141,176}
\definecolor{kuleuven1}{RGB}{82,189,236}
\definecolor{lightgrey}{RGB}{243,243,243}
\definecolor{grey}{HTML}{d6d2d2}
\definecolor{lightblue}{HTML}{a2c1e0}

\usepackage{booktabs}  %
\usepackage{multirow}
\usepackage{tablefootnote} %

\usepackage{tabularx}

\usepackage{threeparttable}

\usepackage{subcaption}
\newlength{\subcaptionverticalspacing}
\DeclareCaptionStyle{figurenote}{font=footnotesize, justification=justified, singlelinecheck=false}

\usepackage{array}
\newcolumntype{S}{>{\centering\arraybackslash}m{2.1cm}}
\newcolumntype{L}{>{\centering\arraybackslash}m{2cm}}
\newcolumntype{M}{>{\centering\arraybackslash}m{1.5cm}}
\newcolumntype{T}[1]{>{\centering\let\newline\\\arraybackslash\hspace{0pt}}m{#1}}
\newcolumntype{C}[1]{>{\centering\arraybackslash}p{#1}}
\usepackage{arydshln}
\usepackage{nicefrac} %
\usepackage{microtype} %
\usepackage{float} %

\usepackage{csquotes}

\usepackage{caption}

\usepackage{datatool}
\DTLsetseparator{,} %

\DTLloaddb{latex_vars}{tables/latex_vars.txt} %
\DeclareRobustCommand{\var}[1]{%
  \DTLfetch{latex_vars}{variable}{#1}{value}%
} %

\usepackage{nomencl}

\makenomenclature

\usepackage[color = lightgrey, colorinlistoftodos, textsize = scriptsize, textwidth = 1.8cm]{todonotes}
\usepackage{xargs} %

\newcommandx{\TODO}[2][1=]{\todo[disable, #1]{#2}} %
\newcommandx{\comment}[2][1=]{\todo[disable, #1]{#2}} %

\usepackage{etoolbox}

%% file: abstract.tex
Incorporating sustainability outcomes and other objectives into economic complexity and relatedness analyses requires detailed product-level indicators. However, such fine-grained measures are often scarcely available and may be biased by unobserved confounding factors. We therefore propose a trade-based Product-level Debiased Machine Learning (P-DML) approach that isolates the contribution of granular (4-digit of the Harmonized System) product exports to a country-level outcome, while accounting for high-dimensional country and product controls. We apply the method to national CO$_2$ emissions and validate the resulting product-level estimates against an external, life cycle-based product emission benchmark. The P-DML estimates correspond considerably better with this benchmark than conventional weighted average-based indicators. Moreover, in a semi-synthetic setting in which the outcome is generated from observed exports and known product emission factors, P-DML recovers information on the true product ranking, whereas the weighted average does not. Together, these results highlight the importance of addressing confounding bias when deriving product-level indicators from an aggregate outcome using trade data.

%% file: corpus.tex
\section{Introduction}

Economic complexity methods offer a useful analytical framework for informing industrial policy \parencite{Juhasz.Lane2024, Stojkoski.Hidalgo2026}. In the context of trade diversification, this typically involves identifying related products as promising development opportunities and assessing them based on their complexity and sustainability impacts \parencite{DeWettinck.etal2025, Hartmann.etal2017, Hartmann.etal2019a}. Incorporating multiple economic and sustainability objectives into this framework requires detailed information on product-level economic, social and environmental impacts. Nevertheless, the availability of fine-grained product-level indicators remains limited across economic, social, and environmental dimensions, with existing sustainability measures primarily covering outcomes such as carbon emissions and water footprints \parencite{Fraccascia.etal2018, Sato2014, Brockhaus.etal2026}. Moreover, existing indicators generally do not account for country-level characteristics that may have confounding effects, potentially resulting in biased results.

To address this lack of detailed product-level metrics, we propose a novel approach to estimate granular product-level indicators from international trade data using double/debiased machine learning (DML) \parencite{Chernozhukov.etal2018}. The DML framework is designed to estimate treatment effects in the presence of high-dimensional confounders while leveraging the flexibility of modern machine learning methods \parencite{Chernozhukov.etal2018, Shi.etal2026}. By combining Neyman orthogonalisation to alleviate regularisation bias with repeated cross-fitting to reduce overfitting bias, this technique can be used to estimate treatment effects under minimal structural assumptions on the functional form of the model \parencite{Fuhr.etal2024}. 

We investigate whether Product-level Debiased Machine Learning (P-DML) can be used to estimate high-dimensional product-level indicators by mapping country-level outcomes to individual products through international trade data. We apply the technique to the case of emissions, aiming to infer information about the emission intensities of individual products, using only national emissions and export data. Specifically, we evaluate the performance of different machine learners for this estimation task, and evaluate the external validity of their estimates using an existing product-emission benchmark. Furthermore, we construct a semi-synthetic outcome from observed exports and known product emission factors, which allows us to evaluate how well P-DML and the weighted average recover the true product effects under increasing levels of noise in the outcome.

Compared to existing approaches for quantifying product sustainability impacts, this DML-based method offers five distinct advantages. First, it is applicable to any policy target of interest, allowing the assessment of the impact of products on any outcome for which country-level variation is observed. This is of particular interest to social or multidimensional sustainability outcomes, for which bottom-up life cycle analyses are generally infeasible. Second, by employing international trade data, the effects can be quantified at high levels of sectoral resolution, such as 4- or 6-digits of the Harmonized System. Third, in contrast to existing methods, we can account for high-dimensional confounding influences that might bias the estimated product effects. Doing this is crucial to avoid spurious associations with other products that tend to be co-exported, or country-level characteristics that correlate with particular exports. Fourth, the technique exploits the full panel data that is available, which gains statistical precision and power over cross-sectional approaches, and allows for modelling unobserved heterogeneity through fixed effects. Fifth, the properties of the DML estimator enable quantification of the statistical uncertainty around the product-level effects, thereby allowing for the construction of valid confidence intervals and conducting significance testing. 

The remainder of this article is structured as follows. Section~\ref{sec:measuring_prod_lvl_sust} provides an overview of existing methods to quantify product sustainability indicators and discusses their inherent limitations. Section~\ref{sec:methods} introduces the DML-based method we propose as an alternative way to estimate these product effects while addressing the aforementioned shortcomings. Sections~\ref{sec:results} and \ref{sec:discussion} respectively present and interpret the results of the analysis, and Section~\ref{sec:conclusion} concludes with recommendations for future research. 

\section{Measuring Product-Level Impacts}
\label{sec:measuring_prod_lvl_sust}

This section establishes the conceptual scope of the analysis by defining product-level impacts, and reviewing existing approaches for quantifying granular product-level indicators. 

\subsection{Defining Product-Level Impacts} 

When evaluating product-level impacts on economic and sustainability outcomes, a distinction should be made between effects arising during production and those occurring throughout consumption \parencite{Bontadini.Vona2023}. For example, products such as solar panels and wind turbines may entail environmental externalities during manufacturing, yet contribute positively to environmental sustainability during operation \parencite{Bontadini.Vona2023}. From this demand-side perspective, products may be classified into sustainable or non-sustainable products based on assumed environmental or social effects during their end use \parencite{Hamwey.etal2013, OECD1999, Mealy.Teytelboym2022}. 

From the supply-side perspective, the impact of a product may refer to any economic or socio-environmental externality arising as a result of its production. Naturally, these effects may differ across countries, as production processes can vary substantially between locations. Nonetheless, quantifying the global average impact of a product on a particular outcome from the supply side may still provide valuable insights that can be used for targeted industrial policy aimed at enhancing production processes or stimulating economic development. In this analysis, we therefore exclusively focus on the supply side, aiming to develop a method for quantifying the impacts associated with the production of goods, as opposed to those associated with their final consumption. 

\subsection{Existing Approaches for Quantifying Product-Level Indicators}
\label{sec:existing_approaches}

Methods for quantifying supply-side product-level indicators can broadly be classified into two categories: bottom-up and top-down approaches. 

Bottom-up approaches, such as product life cycle (PLC) analyses, are often highly resource-intensive, which substantially restricts their coverage \parencite{Sato2014, Lizarzaburu-Aguinaga.BenitesAlfaro2026}. Additionally, the costly nature and extensive data requirements often limit PLC analyses to a narrow set of products or processes, restricting cross-study comparability \parencite{Lizarzaburu-Aguinaga.BenitesAlfaro2026, Pelletier.etal2018}. Therefore, researchers frequently rely on top-down approaches, in which country-level variation in sustainability outcomes is used to construct product-level indicators. Generally, this involves mapping country-level information to the product-level via location-activity linkages, such as production or trade networks. 

\nomenclature[]{PLC}{Product Life Cycle}

A first example of this are environmentally extended input-output (EEIO) based analyses, in which sectoral input-output tables are augmented with environmental accounts to attribute emissions to final products \parencite{Leontief1941, Leontief1970, Yang.etal2017}. Nevertheless, due to the limited sectoral resolution of this input-output data, the resulting emission factors are often only available at the aggregate sector level \parencite{Rodrigues.etal2018, Bontadini.Vona2023}. This coarse resolution is particularly restrictive given that complexity-relatedness analyses are typically conducted at a highly disaggregated product level.

For this reason, in the economic complexity literature, weighted average-based methods are often used to quantify product sustainability indicators which can be computed at finer levels of detail. Commonly, the product indicator is defined as a weighted average of the sustainability performance of its main exporters. This technique has been applied to various outcomes\footnote{Earlier indicators often use different weighting schemes than recent ones.}, such as income \parencite{Hausmann.etal2007, Kwan2002, Lall.etal2006}, income inequality \parencite{Hartmann.etal2017}, (un)employment \parencite{Adam.etal2023}, physical and human capital \parencite{Shirotori.etal2010}, emission intensity \parencite{Romero.Gramkow2021, Lapatinas.etal2019, Perez-Hernandez.etal2025, Montiel-Hernandez.etal2026}, arable land \parencite{Shirotori.etal2010}, composite environmental performance \parencite{Lapatinas.etal2019}, and social progress \parencite{DeWettinck.etal2025}. Since we will use the weighted averages as a comparator to contrast with our machine learning estimates, their formal definition is presented in Section~\ref{sec:wavg}. Notably, the use of country-level data to construct product-level indicators is a central feature of the economic complexity framework. For instance, the original method of reflections defines the product complexity index (PCI), which captures the technological sophistication of a product, as an iterated average of country- and product-level information \parencite{Hidalgo2021, Hidalgo.Hausmann2009}. The main innovation underlying the PCI is its use of unsupervised dimensionality reduction techniques to extract product-level information from the country-product specialisation network. Here, we instead leverage additional country-level sustainability outcomes to infer product-level information within a supervised learning setting. 

\nomenclature[]{PCI}{Product Complexity Index}

The use of trade data as a proxy for production when constructing these averages can be motivated by reasons of data availability, homogeneity, and quality \parencite{Saltarelli.etal2020, Bustos.etal2012}. \textcite{Saltarelli.etal2020} show that exports serve as a good proxy for internal production, especially for physical goods. Hence, the primary advantage of these weighted averages is that they allow researchers to assign a continuous value to each product in the dataset for any outcome of interest at high levels of granularity. Nevertheless, these measures suffer from some key limitations. 

Most notably, these weighted averages are purely associational, and may therefore suffer from endogeneity issues \parencite{DeWettinck.etal2025a}. For instance, their estimation does not take into account any other country-level characteristics that might confound the relationship between exports and the sustainability outcome. For example, omitted covariates like income, population, technology, and energy mix might influence both exports and the outcome, thereby introducing confounding bias. Additionally, the strong interdependence among product exports, as implied by the principle of relatedness \parencite{Hidalgo.etal2018, Hidalgo.etal2007}, means that each product itself may confound the effects of other products. Therefore, when estimating the effect of a given product $p$, the entire export structure of each country must be held constant to effectively isolate the influence of $p$. However, due to substitution effects and heterogeneous impacts across products, this requires fixing exports at a fine-grained level rather than through aggregate exports alone. This, in turn, gives rise to a high-dimensional regression setting that can be challenging for classical statistical models. Section~\ref{sec:bridging_levels} expands in more detail on this issue.

Next to this endogeneity concern, the weighted averages used in the literature rely exclusively on cross-sectional or temporally averaged data, thereby ignoring the available longitudinal information. Besides increasing sensitivity to short-term export fluctuations, this lowers estimation precision and efficiency, and prevents the modelling of unobserved heterogeneity through fixed effects. Furthermore, this weighted average approach does not quantify the uncertainty of the estimates, making it difficult to evaluate the statistical significance of the resulting product scores. Lastly, these weighted averages typically rely on a binarised specialisation network (usually retaining only `specialised' exporters of a product) which discards information from all other countries.

To address these limitations, the next section presents a product-level debiased machine learning-based method to estimate product sustainability indicators, which (i) is still applicable to any target of interest, (ii) can be done at a high level of resolution (4- or 6-digits of the Harmonized System, HS), (iii) accounts for high-dimensional confounding influences, (iv) exploits the available panel data, and (v) quantifies the statistical uncertainty associated with these estimates. 

\section{Data and Methods}
\label{sec:methods}

This section outlines the data and methods used in this analysis. Section~\ref{sec:bridging_levels} gives a general overview of the proposed P-DML method to estimate product-level indicators from trade data, while Section~\ref{sec:wavg} outlines the conventional weighted average-based indicators against which P-DML is compared. Section~\ref{sec:plm} discusses the partially linear regression model that is used to quantify the relation between exports and the outcome, and Sections~\ref{sec:learners} and \ref{sec:dml} discuss the machine learners and double/debiased machine learning strategy employed in the analysis. Section~\ref{sec:data_and_validation} presents the data sources and the design that is used to validate the P-DML and WAVG estimates. 

\subsection{Bridging Levels of Analysis}
\label{sec:bridging_levels}

Similar to the top-down methods discussed in Section~\ref{sec:existing_approaches}, P-DML exploits variation in a country-level outcome to quantify product-level indicators, by linking them through a location-activity network. While input-output-based analyses use production networks, we utilise the structure of the international trade network to link the country outcome to products. 

In each period $t \in \{1, \dots, T\}$, this trade network consists of countries $c \in \{1, \dots, C\}$ and products $p \in \{1, \dots, P\}$, which are connected through the treatment variable $D_{ctp}$, which are the exports of product $p$ by country $c$ at time $t$. Hence, our goal is to map a scalar country-level outcome $Y_{ct} \in \mathbb{R}$ to each individual product $p$, by leveraging the links in the export network contained in the export vector $\symbfit{D}_{ct} = [D_{ctp}] \in \mathbb{R}^P$. This mapping from  $Y_{ct}$ to $D_{ctp}$ is described by product-level indicators $\theta_p$, which represent the association between the outcome and the export of each product $p$. 

However, simultaneously estimating all of these parameters $\theta_p$ is challenging, given that the number of products $P$ is generally much greater than the number of countries $C$. As a result, classical statistical models to estimate the association between each product export $D_{ctp}$ and the outcome $Y_{ct}$ will be unidentified or severely ill-conditioned. Moreover, estimation is further complicated by the presence of other characteristics $\symbfit{X}_{ctp}$ that may jointly influence the outcome $Y_{ct}$ and exports $D_{ctp}$. If not properly accounted for, their presence may introduce confounding bias in the estimates of the product-level effects $\smash{\hat{\theta}}_p$. In the context of trade data, this set of confounders in $\symbfit{X}_{ctp}$ consists of two parts. 

The first component $\symbfit{W}_{ct}$ contains $q$ country-level characteristics that may directly influence both the treatment and outcome. In the case of national emissions, these may include factors like 
gross domestic product (GDP),
population total,
economic complexity, 
final consumption expenditure, 
energy intensity of GDP, and 
renewable energy as a percentage of total energy consumption 
(see Appendix~\ref{appendix:var_descr} for a complete overview). Moreover, there may be unobserved (time-invariant) country characteristics that have confounding influences, represented by $\alpha_c$. 

Next, since we know from the principle of relatedness that products tend to be heavily co-exported (meaning that generally $\operatorname{Cov}(D_{ctp}, D_{ctp^\prime}) \ne 0$) \parencite{Hidalgo.etal2018, Hidalgo.etal2007}, the effect of each product may be confounded by all other products. Therefore, when estimating the effect of product $p$, a second confounding component $\symbfit{D}_{ct}^{-p}$ which contains the exports of the remaining $P - 1$ products, should be taken into account, ensuring that the model fixes the export baskets of countries. 

Hence, the resulting vector of observed confounders ${\symbfit{X}_{ctp} \equiv (\symbfit{W}_{ct}, \symbfit{D}_{ct}^{-p})^\top \in \mathbb{R}^{q + P - 1}}$ is extremely high-dimensional relative to the number of observations of countries $C$, rendering classical models unidentifiable. Therefore, we rely on flexible machine learning methods that are able to handle this high-dimensional regression problem.

\begin{figure}[H]
    \centering
    \includegraphics[width=\colfigwidth{0.90}{0.55}\linewidth]{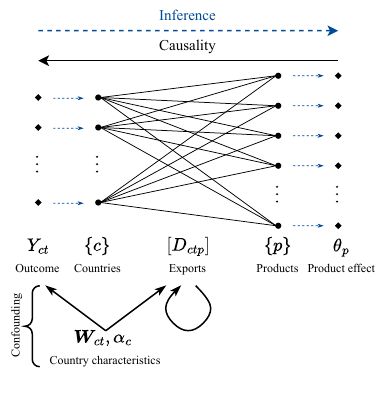} %
    \caption{Conceptual Diagram of the Estimation Framework Linking Exports to the Outcome While Addressing Confounding}
    \caption*{\textit{Note:} Lines represent the exports $D_{ctp}$ linking countries $\{c\}$ to products $\{p\}$, through which the country outcome $Y_{ct}$ is mapped to the product effects $\theta_p$. Country characteristics ($\symbfit{W}_{ct}$, $\alpha_c$) and the exports themselves (circular arrow) confound this mapping.}
    \label{fig:bridging_levels}
\end{figure}

Figure~\ref{fig:bridging_levels} illustrates the general setup of the estimation framework, in which the joint distribution of the trade network $[D_{ctp}]$ and country outcome $Y_{ct}$ are used to infer the product-level indicators $\smash{\hat{\theta}}_p$, while accounting for the confounding influences of the observed and unobserved country-characteristics ($\symbfit{W}_{ct}$ and $\alpha_c$, respectively), as well as the exports $[D_{ctp}]$ themselves. 

Although the underlying causal process is assumed to run from the product- to the country-level, inference occurs in the opposite direction. The approach propagates variation in the country-level outcome through the trade network to estimate the product-level indicators, thereby bridging levels of analysis. 

Economic complexity measures have a similar goal: to generate product- (and country-) level information using the structure of the international trade network. However, complexity metrics achieve this by reducing the dimensionality of the network using unsupervised learning techniques akin to matrix factorisation, thereby resulting in a low- or even one-dimensional representation of the network \parencite{Hidalgo2021, Burauel.etal2025, Mealy.etal2019, McNerney.etal2025, Sciarra.etal2020}. This idea of moving from high-dimensional input features (e.g. product exports) to learn a lower-dimensional construct (e.g. country complexity) that is useful to explain macroeconomic phenomena also underlies other trade-based applications of dimensionality reduction techniques such as matrix completion methods \parencite{Gnecco.etal2022}, principal smooth-dynamics analysis \parencite{Brummitt.etal2020}, matrix factor models \parencite{Chen.etal2024}, and causal representation learning \parencite{Burauel.etal2025}. In this sense, the method proposed here is doing the opposite: instead of compressing a high-dimensional input into a lower-dimensional output, it uses a supervised learning algorithm to map a scalar outcome to a high-dimensional set of products using the links in the trade network.\footnote{As a conceptual schematic, one could view the above-mentioned dimension reduction methods as generating the mapping ${\symbfit{D}_{ct} \in \mathbb{R}^P \longmapsto \symbfit{Z}_{ct} \in \mathbb{R}^K}$, where $\symbfit{Z}_{ct}$ is the low-dimensional representation of $\symbfit{D}_{ct}$ with dimension $K \ll P$ (or in the case of $Z_{ct} = \mathrm{ECI}_{ct}$, even $K = 1$), while our goal is to map the joint distribution of the outcome, exports, and confounders onto a $P$-dimensional vector of parameters: ${\mathbb{P}(Y_{ct}, D_{ctp}, \symbfit{X}_{ctp}) \longmapsto \symbfit{\theta} \in \mathbb{R}^P}$, which may be higher-dimensional than the individual input vectors.} As such, the approach is related to the ecological inference problem, in which conclusions about micro-level phenomena are drawn from aggregate-level data \parencite{Schuessler1999, Yule1903, King1997}. 

\subsection{Weighted Average-Based Indicators}
\label{sec:wavg}

To evaluate the performance of the P-DML estimates, we compare them against the traditional weighted average-based measures for product-level indicators. Conventionally, the weighted average-based performance indicator of a product $p$ is defined as the export-weighted average performance of its main exporters. Formally, this is denoted as 
\begin{equation}\label{eq:wavg}
    \mathrm{WAVG}_{pt} = \frac{1}{\sum_c M_{ctp} s_{ctp}} \sum_c M_{ctp} s_{ctp} Y_{ct}
\end{equation}
with
\begin{equation}
    s_{ctp} = \frac{D_{ctp}}{\sum_{p^\prime} D_{ctp^\prime}},
\end{equation}
where $Y_{ct}$ is the outcome of country $c$ at time $t$, $D_{ctp}$ represents the exports of product $p$ by country $c$ in year $t$ (in either USD, denoted by $E_{ctp}$, or kg, denoted by $Q_{ctp}$), and $s_{ctp}$ is the export share of $p$ in the export basket of $c$ in year $t$ \parencite{Hartmann.etal2017, DeWettinck.etal2025a, Hausmann.etal2007}. Next, $M_{ctp}$ is a binary indicator that equals $1$ when in year $t$, the country has a revealed comparative advantage (RCA) in exporting $p$ and $0$ otherwise\footnote{Formally, the RCA of country $c$ in product $p$ in year $t$ is defined as the ratio between the share of the country's exports devoted to $p$, and the share of $p$ in the global exports, which is expressed as $\mathrm{RCA}_{ctp} = \left (E_{ctp} / \sum_{p^\prime}E_{ctp^\prime}\right) \big{/} \left ( \sum_{c^\prime} E_{c^\prime t p} / \sum_{c^\prime p^\prime} E_{c^\prime t p^\prime} \right)$ \parencite{Balassa1965}.}, which ensures that $\mathrm{WAVG}_{pt}$ is only dependent on the performance of \textit{specialised} exporters of that product.

\nomenclature[]{$\mathrm{RCA}_{cp}$}{Revealed Comparative Advantage of country $c$ in product $p$}

Importantly, $\mathrm{WAVG}_{pt}$ also links back country-level variation in $Y_{ct}$ through the structure of the country-product trade network, but does not incorporate any other country-level information. Hence, the resulting indicator should be interpreted as the average outcome of the main exporters of that product, and not as the expected impact of exporting $p$ on the country-level outcome. 

\subsection{Partially Linear Panel Model}
\label{sec:plm}

\begin{figure}[H]
    \centering
    \includegraphics[width=\colfigwidth{0.85}{0.50}\linewidth]{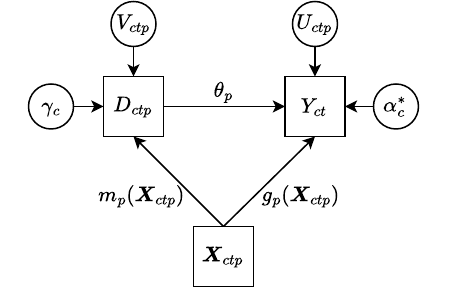}
    \caption{Causal Graph of the Partially Linear Panel Model for Product $p$}
    \caption*{\textit{Note:} $\theta_p$ is the target parameter, $m_p(\cdot)$ and $g_p(\cdot)$ capture the effects of the controls $\symbfit{X}_{ctp}$ on the treatment $D_{ctp}$ and outcome $Y_{ct}$, $\gamma_c$ and $\alpha_c^\ast$ are country fixed effects, and $V_{ctp}$ and $U_{ctp}$ are error terms.} %
    \label{fig:causal_graph_narrow} 
\end{figure}

To accommodate the limitations of the weighted averages discussed in Section~\ref{sec:existing_approaches}, we propose a model-based procedure to estimate product-level indicators. For each HS4-digit product, we fit a partially linear panel regression (PLPR) model with country fixed effects \parencite{Clarke.Polselli2026}. In this setting, the continuous treatment variable $D_{ctp}$ denotes the exports of product $p$, which is related to the country-level outcome $Y_{ct}$, while controlling for a set of country-specific confounders $\symbfit{X}_{ctp}$. Figure~\ref{fig:causal_graph_narrow} portrays the assumed causal structure among these variables for a given product $p$.

The corresponding structural model for product $p$ is given by
\begin{equation}
    \label{eq:structural}
    Y_{ct} = D_{ctp} \theta_p + g_p(\symbfit{X}_{ctp}) + \alpha_c^\ast + U_{ctp}
\end{equation}
where $Y_{ct}$ denotes the national CO$_2$ emissions of country $c$ in year $t$ (in $1000~\mathrm{kg}$) and $D_{ctp}$ represents the treatment variable capturing the exports of product $p$ by country $c$ in year $t$ ($Q_{ctp}$, in $1000~\mathrm{kg}$), which is linearly related to the outcome through $\theta_p$. By contrast, the confounders $\symbfit{X}_{ctp}$ are related to the outcome through the nuisance function $g_p(\cdot)$, on which no assumptions are made about its functional form, \textit{ex ante}. Although this nuisance function is not directly of interest, estimating it is necessary to obtain the target parameter $\smash{\hat{\theta}}_p$. Lastly, $\alpha_c^\ast$ are country fixed effects which capture time-invariant country characteristics, and $U_{ctp}$ are residual errors assumed to be ${\mathbb{E}[U_{ctp} \mid D_{ctp}, \symbfit{X}_{ctp}, \alpha_c^\ast] = 0}$. This semiparametric specification allows us to estimate the linear treatment effect $\theta_p$ of each product $p$ while accounting for high-dimensional and potentially non-linear confounding influences. Formally, $\theta_p$ is the expected change in the country-level outcome associated with a one-unit increase in the exports of product $p$, holding the confounders $\symbfit{X}_{ctp}$ and the country fixed effects constant. In this setting, $\theta_p$ can only be interpreted as the causal effect of exporting product $p$ on the country-level outcome, if conditional exogeneity holds. That is, after conditioning on the covariates and fixed effects, no unobserved time-varying confounder jointly affects the treatment and outcome.

As discussed in Section~\ref{sec:bridging_levels}, these confounders in $\symbfit{X}_{ctp}$ are very high-dimensional relative to the number of country-year observations. Additionally, the confounders may enter the nuisance function nonlinearly, reflecting both interactions among covariates and other forms of nonlinear dependence. For these two reasons, we resort to the double/debiased machine learning framework introduced by \textcite{Chernozhukov.etal2018} to estimate the model. 

Yet, rather than estimating equation~(\ref{eq:structural}) directly, we follow \textcite{Chernozhukov.etal2018} and \textcite{Clarke.Polselli2026} by resorting to the partialled-out partially linear panel regression (PO-PLPR) model 
\begin{equation}
    \label{po_plpr_outcome}
    Y_{ct} = V_{ctp} \theta_p + \ell_p(\symbfit{X}_{ctp}) + \alpha_c + U_{ctp}
\end{equation}
\begin{equation}
    V_{ctp} = D_{ctp} - m_p(\symbfit{X}_{ctp}) - \gamma_c
\end{equation}
with residuals ${\mathbb{E}[U_{ctp} \mid V_{ctp}, \symbfit{X}_{ctp}, \alpha_c] = 0}$ and ${\mathbb{E}[V_{ctp} \mid \symbfit{X}_{ctp}, \gamma_c] = 0}$, where the outcome model (\ref{po_plpr_outcome}) incorporates the residualised treatment $V_{ctp}$ rather than the original treatment $D_{ctp}$. In the outcome equation of this PO-PLPR model, the nuisance function is given by $\ell_p(\symbfit{X}_{ctp}) = g_p(\symbfit{X}_{ctp}) + m_p(\symbfit{X}_{ctp}) \theta_p$ and the fixed effects by $\alpha_c = \alpha_c^\ast + \gamma_c \theta_p$ \parencite{Clarke.Polselli2026}. This representation orthogonalises the treatment with respect to the controls, thereby isolating the variation in exports that is not explained by the observed confounders and fixed effects \parencite{Ahrens.etal2026}. 

\subsection{Machine Learners}
\label{sec:learners}

Because of the high-dimensional and potentially nonlinear nature of the confounding influences of $\symbfit{X}_{ctp}$, we estimate the nuisance functions $\ell_p(\cdot)$ and $m_p(\cdot)$ using flexible machine learners. We contrast three learning algorithms that differ in their regularisation and capacity to capture nonlinear interactions: ordinary least squares (OLS), ridge regression, and LightGBM. 

First, we use OLS as a baseline to compare other models to. Given the high-dimensional and multicollinear nature of this regression problem, OLS is expected to exhibit poor predictive performance, underscoring the need for more flexible models \parencite{Wooldridge2002}. Indeed, the mean Spearman rank correlation across export pairs $(E_{cp}, E_{cp^\prime})$ was $\var{D_cp_mean_cor}$ in 2022, with $\var{pct_D_cp_cor_above_treshold}~\%$ of rank correlations exceeding $\var{D_cp_cor_treshold}$. Next to the OLS baseline, we therefore use ridge regression, which adds a penalty for model complexity to the OLS loss function \parencite{Hoerl.Kennard1970}. This choice for ridge is motivated by its stability under high multicollinearity among the predictors \parencite{Hoerl.Kennard1970, Bontempi2025}. Contrary to the least absolute shrinkage and selection operator (LASSO) estimator \parencite{Tibshirani1996}, ridge assumes a dense parameter structure, meaning that all predictors can have a nonzero impact on the outcome. This is in contrast with the approximate sparsity assumption of LASSO, which shrinks many coefficients exactly to zero, thereby potentially excluding many products from the model. Lastly, we employ LightGBM, which is a gradient-boosting framework that sequentially fits an ensemble of decision trees, each correcting the residual errors of its predecessors \parencite{Ke.etal2017, Friedman2001}. Its flexible tree-based architecture enables the model to inherently capture interaction effects and other nonlinear relationships.

A key advantage of DML is that any supervised learning algorithm can be used to estimate the nuisance functions, such as, among others, extreme gradient boosting machines (XGBoost), support vector machines, or artificial neural networks. Moreover, although we employ the same learning algorithm for both nuisance functions, the framework permits the use of different learners for estimating $\ell_p(\cdot)$ and $m_p(\cdot)$. 

\subsection{Double/Debiased Machine Learning}
\label{sec:dml}

Although the flexibility of these machine learners enables the modelling of complex high-dimensional relationships, their use introduces two sources of bias. First, the high-dimensional nature of the controls requires some form of regularisation, meaning that some penalty for model complexity is imposed. This procedure reduces the variance of the estimators at the cost of some regularisation bias \parencite{Shi.etal2026}. As a result, the estimated nuisance function will not be equal to the true nuisance functions, introducing approximation error in the model \parencite{Chernozhukov.etal2018, Ahrens.etal2026}. Second, $\smash{\hat{\theta}}_p$ is obtained by regressing the residualised outcome on the residualised treatment. If the same observations are used both to train the nuisance learners and to compute these residuals, the learners are at risk of overfitting the training data \parencite{Chernozhukov.etal2018}. In this case, the nuisance estimates may not only capture the underlying signal, but also idiosyncratic noise, leading to imperfect residualisation. Consequently, the residualised treatment and outcome variables may be contaminated by shared estimation error, which generates spurious association between them, thereby biasing the target parameter estimate $\smash{\hat{\theta}}_p$. DML addresses these two sources of bias through Neyman orthogonality and cross-fitting. 

First, it employs Neyman-orthogonal score functions, which ensures that small errors in the nuisance estimates due to regularisation have no first-order effect on the target parameter \parencite{Chernozhukov.etal2018}. In practice, this amounts to partialling out the controls from both the outcome and the treatment and estimating $\theta_p$ by regressing the outcome residuals on the treatment residuals, in the spirit of \textcite{Robinson1988}. In addition, overfitting bias is mitigated through cross-fitting, which is an efficient resampling technique that ensures that the nuisance functions are estimated on different data folds than those used in the final-stage regression \parencite{Chernozhukov.etal2018, Ahrens.etal2026}. This eliminates the dependence between estimation noise and the residuals, reducing bias in the final estimate. However, in the context of panel data, within-country autocorrelation introduces dependencies between observations across folds. To address this, we employ block $k$-fold cross-fitting, in which all observations of a given country are assigned to the same fold \parencite{Clarke.Polselli2026}. Since this assignment of observations into ${K_\mathrm{CF} = \var{n_crossfit_folds_main}}$ folds introduces some randomness, we repeat this procedure ${R_\mathrm{CF} = \var{n_crossfit_reps_main}}$ times to obtain more stable results.\footnote{We find that increasing $K_\mathrm{CF}$ and $R_\mathrm{CF}$ beyond $\var{n_crossfit_folds_main}$ does not meaningfully increase model performance while substantially increasing computational costs.} The final estimate is then obtained by taking the median across all repetitions. Furthermore, unobserved country heterogeneity is modelled through exact first-differencing (see \cite{Clarke.Polselli2026} for an overview), and standard errors are clustered at the country level.\footnote{All models are estimated in \texttt{Python} using the \texttt{DoubleML} package \parencite{Bach.etal2024d}, with learners from \texttt{scikit-learn} \parencite{Pedregosa.etal2011} and \texttt{LightGBM} \parencite{Ke.etal2017}. Claude Code (Anthropic) was used as a coding assistant; all output was reviewed and verified by the author.} Finally, Appendix~\ref{appendix:hyperparameters} reports the complete hyperparameter tuning grids for the machine learners. The hyperparameters are tuned separately for nuisance learners $\ell(\cdot)$ and $m(\cdot)$, and independently for each treatment model $p$. Consequently, the tuning grid is searched $\var{n_products_estimated}$ times per nuisance learner, making the tuning the dominant computational cost of the P-DML procedure. Since both tuning and training are performed independently for each treatment, however, both steps can be parallelised across treatments. 

\subsection{Data and Validation Design}
\label{sec:data_and_validation}

We contrast the performance of P-DML and the weighted average method in both an empirical and semi-synthetic setting. These two settings differ in the outcome variable ($Y_{ct}$) that is used, and in the product-level benchmark against which the $\smash{\hat{\theta}}_p$ estimates are validated. In the empirical setting, we use observed country emissions as the outcome, and validate the resulting estimates with an external product emission dataset. In contrast, in the semi-synthetic setting, we combine \textit{known} product-level indicators with empirical trade flows to generate a semi-synthetic aggregate country-level outcome, which enables us to validate the estimates against the truth. 

Both settings use observed export data from CEPII BACI, containing unilateralised exports at the 4-digit level of the Harmonized System (HS92 classification) from $\var{pdml_main_sample_year1}$ to $\var{pdml_main_sample_yearT}$ \parencite{Gaulier.Zignago2010}. As is conventional in the economic complexity literature, we remove small nodes in the trade network to reduce noise arising from volatile trade flows \parencite{Hartmann.etal2017, Pinheiro.etal2022, Stojkoski.etal2023}. Specifically, we exclude products with global exports less than \var{tot_exp_p_threshold} USD, and countries with total exports less than \var{tot_exp_c_threshold} USD or a population smaller than \var{pop_tot_threshold} in \var{sample_selection_year}. Our final sample covers \var{sample_exp_share}~\% of global trade and \var{sample_pop_share}~\% of the world population. Additionally, missing exports are imputed by zero \parencite{Silva.Tenreyro2006, Yotov.etal2017}. This assumption is justified by the use of unilateralised export data, whereby a missing observation for product $p$ in country $c$ implies that not a single importing country has reported a corresponding trade flow. Finally, export quantities $Q_{ctp}$ (in kg) that are missing despite positive export values $E_{ctp}$ (in USD), or whose unit value $E_{ctp}/Q_{ctp}$ deviates by more than a factor $\var{export_unit_value_outlier_factor}$ from the product-year median across exporters, are replaced by $E_{ctp}$ divided by the country-product median of the plausible unit values. Without this correction, a handful of records, such as China's exports of HS 2201 (water) at a small fraction of the median unit value, would dominate the variation in quantity changes.

First, we apply P-DML and the weighted average-based method to an empirical outcome, country-level carbon emissions, and use an external product emission factors benchmark to validate the resulting estimates. Specifically, we use the annual national CO$_2$ emissions (excluding land-use change, in metric tonnes) from the Global Carbon Budget 2024 \parencite{Friedlingstein.etal2025}, as processed by Our World in Data, as the empirical outcome. We focus on CO$_2$ emissions because, unlike most sustainability outcomes, a product-level benchmark exists against which the estimates can be validated: the dataset compiled by \textcite{Sato2014}, which contains product life cycle-based emission factors (denoted by $\mathrm{CO}_{2p}^\mathrm{Sato}$) for $\var{n_products_sato}$ 4-digit HS product codes\footnote{The $\var{n_sitc3_sato_products}$ 4-digit Standard International Trade Classification (SITC), revision 3 codes in \textcite{Sato2014} are mapped to $\var{n_products_sato}$ 4-digit HS codes using the \texttt{concordance} package developed by \textcite{Liao.etal2020}.} expressed in kg of CO$_2$ per kg of product produced. By correlating $\smash{\hat{\theta}}_p$ and $\mathrm{WAVG}_p$ against the $\mathrm{CO}_{2p}^\mathrm{Sato}$ benchmark, we can externally validate whether P-DML and the weighted average are able to rank products according to their emission intensities, using only national emissions and country-product-level export data. 

However, while the \textcite{Sato2014} dataset contains emission factors for more than a thousand unique product codes, its effective resolution is much lower, as revealed by the many products that get identical emission factors assigned (see Appendix~\ref{appendix:sato_granularity}). For this reason, we exclude low-resolution products for which there are other products with the \textit{exact} same product emission factor when evaluating the correspondence between $\mathrm{CO}_{2p}^\mathrm{Sato}$ and the P-DML or WAVG estimates. This allows us to assess the external validity of the estimates using the $\var{n_products_in_granular_sato_product_subsample}$ products for which we have high confidence that the benchmark value is specific to that 4-digit product, rather than a value shared across an entire product group or the imputed world average. Therefore, treatments are restricted to the $\var{n_products_estimated}$ granular Sato products, while the controls still contain all $\var{pdml_main_n_hs4_controls}$ other HS4 products.

Second, we evaluate P-DML and the weighted average by applying both methods to a semi-synthetic outcome variable that is simulated using empirical export data and known product-level indicators. Rather than generating fully synthetic product effects, we use \citeauthor{Sato2014}'s observed emission factors because this preserves the empirical relationship between product emission intensities and export patterns. By generating the outcome using these known product emissions and trade flows, we can evaluate the resulting $\smash{\hat{\theta}}_p$ estimates and $\mathrm{WAVG}_p$ indicators by directly comparing them against the true $\theta_p$ values. 

The semi-synthetic outcome is generated through the data generating process (DGP)
\begin{equation}\label{eq:simulated_outcome}
    Y_{ct}^\mathrm{syn} = b + \sum_p \theta_p D_{ctp} + f(\symbfit{W}_{ct}) + e_{ct}
\end{equation}
where $b$ represents the baseline outcome set to $10^6$, the known product-level effects $\theta_p$ are all $\var{n_products_sato}$ empirical $\mathrm{CO}_{2p}^\mathrm{Sato}$ emission factors, and $D_{ctp}$ are the observed exports of product $p$ by country $c$ in year $t$ (in 1000 kg). Next, $f(\symbfit{W}_{ct})$ is a linear function connecting 5 observed country-level variables to the outcome with trivial coefficients.\footnote{The standardised country-level variables are combined with weights of either $-1$ or $1$, as their precise values are not substantively important. The resulting index is rescaled such that the standard deviation of its annual changes equals half that of the product signal. Here, it is only included to introduce a country-level signal that determines the outcome.} Finally, $e_{ct}$ is a random noise term, drawn independently across country-years from an exponential distribution (which keeps the simulated emissions positive). The scale of the noise is set separately for each country, such that the standard deviation of its annual changes equals a fixed proportion $\kappa$ of the standard deviation of the annual changes in that country's product signal $\sum_p \theta_p D_{ctp}$. This relative noise scale $\kappa$ thus controls how much unexplained variation the outcome contains, independently of the size of each country's exports (see Appendix~\ref{appendix:synthetic_noise} for details). As a result, the outcome is a function of empirical exports and country-level confounders, and known product- and country-level parameters. Note that the purpose of this semi-synthetic outcome DGP is to evaluate the ability of the P-DML model versus the weighted average to recover the true $\theta_p$ values using only information about the aggregate outcome $Y_{ct}$ and exports $D_{ctp}$, in the presence of confounders and random noise. 

Following the existing literature \parencite{Lapatinas.etal2019, Romero.Gramkow2021, Perez-Hernandez.etal2025, Montiel-Hernandez.etal2026}, the WAVG indicator (usually referred to as the ``product emission intensity index'', PEII) uses emission intensity (carbon intensity of GDP in kg CO$_2$ per 2021 PPP \$ of GDP) as the target variable, and export quantities in kg to construct the export shares.\footnote{The results are nearly identical when using export values in USD.} However, because this target measures emission intensity per dollar of GDP, whereas the \textcite{Sato2014} benchmark is expressed per kg of product, we also construct a second WAVG indicator whose target variable is national CO$_2$ emissions per kg of total exports. We compute both WAVG indicators annually using equation~(\ref{eq:wavg}), and then temporally average them across all years to get a single score for each WAVG per product. 

Finally, remaining country covariates are obtained from the World Development Indicators (WDI) of \textcite{TheWorldBank2026} and \textcite{EnergyInstitute.etal2026}. Appendix~\ref{appendix:var_descr} provides an overview of all variables and data sources.

\section{Results}
\label{sec:results}

Below, the results of the analysis are presented. Section~\ref{sec:learner_comparison} compares different learning algorithms to estimate the nuisance functions in the fully empirical setting, while Section~\ref{sec:synthetic_design} presents results using the semi-synthetic outcome. 

\subsection{Learner Comparison in Empirical Setting}
\label{sec:learner_comparison}

Table~\ref{tab:run_comparison_latex_table_learners} contains the results of the OLS, ridge, and LightGBM learners that were trained using the empirical national emissions outcome, as well as the corresponding weighted average indicators. The table reports the predictive performance, statistical uncertainty, and correspondence with the external $\mathrm{CO}_{2p}^\mathrm{Sato}$ benchmark for each learner and the weighted averages (all performance and validation metrics are defined in Appendix~\ref{appendix:model_performance_metrics}). Additionally, the table displays information on the controls and DML estimation. Since each model is estimated once for every treatment $p$, the fit statistics are averaged across products to enable comparison across learners. Winning metrics are indicated in bold.

\input{tables/run_comparison_latex_table_learners}

First, the median out-of-fold root mean squared errors (RMSEs) quantify the goodness of fit of the nuisance functions, averaged across all products. The high median RMSEs of the OLS model show that it struggles with predicting both the outcome ($\ell_p(\cdot)$) and treatment variables ($m_p(\cdot)$), using the high-dimensional predictors. By comparison, the two machine learners have median RMSEs that are an order of magnitude smaller, indicating better predictive performance. Next, the country-clustered standard errors (SE) quantify the average uncertainty around the $\smash{\hat{\theta}}_p$ estimates. While both ridge and LightGBM achieve a comparable goodness of fit, the treatment effects are estimated more precisely by the ridge model. %

Next, to evaluate the external validity of the P-DML estimates and weighted averages, we assess their correspondence with the life cycle-based product emission factors of \textcite{Sato2014}, which serve as our external benchmark. The Spearman and Kendall's correlation coefficients in Table~\ref{tab:run_comparison_latex_table_learners} reveal that the OLS estimates do not rank correlate significantly with the benchmark (Spearman $\rho = \var{ols_benchmark_spearman_corr}$, $p \var{ols_benchmark_spearman_corr_p_value}$), whereas the ridge ($\rho = \var{ridge_benchmark_spearman_corr}$, $p \var{ridge_benchmark_spearman_corr_p_value}$) and LightGBM ($\rho = \var{lightgbm_benchmark_spearman_corr}$, $p \var{lightgbm_benchmark_spearman_corr_p_value}$) estimates achieve positive and significant correlations with the external benchmark. Similar to the OLS model, the GDP-based WAVG achieves virtually no correlation ($\rho = \var{wavg_gdp_benchmark_spearman_corr}$, $p \var{wavg_gdp_benchmark_spearman_corr_p_value}$), whereas the export volume-based WAVG correlates weakly with the benchmark ($\rho = \var{wavg_per_kg_benchmark_spearman_corr}$, $p \var{wavg_per_kg_benchmark_spearman_corr_p_value}$). 

\begin{figure*}[!htb]
    \centering
    \includegraphics[width=\linewidth]{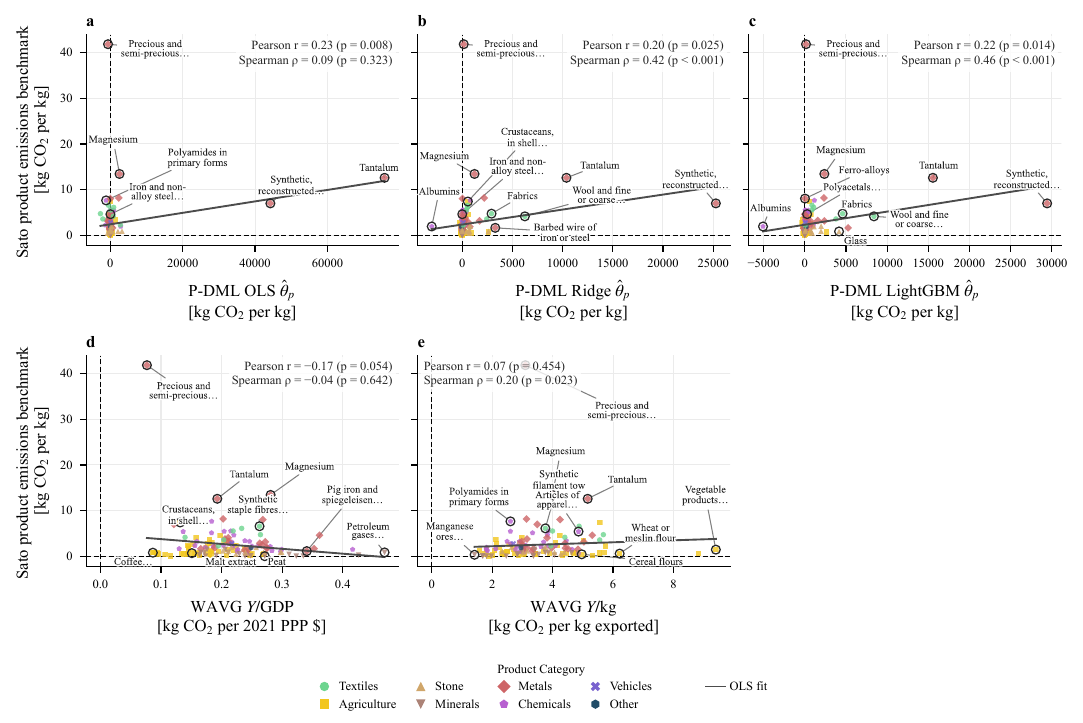}
    \caption{Benchmark Correlations of P-DML Estimates vs Weighted Averages}
    \label{fig:dml_vs_wavg_validation_selected}
    \caption*{\textit{Note:} Panels~a--c show the P-DML estimates of the OLS, ridge and LightGBM learners, and panels~d and e the WAVG indicators with emissions per unit of GDP and per kg exported as targets, against the \textcite{Sato2014} benchmark. Solid lines show OLS fits.}
\end{figure*}

These findings are further supported by the mean absolute and root mean squared rank deviations, which confirm that the machine learner estimates more closely reproduce the benchmark's product ranking than the OLS estimates or weighted average indicators. Finally, we see that the ridge model achieves smaller relative deviations from the benchmark, potentially reflecting the greater precision of its estimates. Figure~\ref{fig:dml_vs_wavg_validation_selected} visualises the relationship between the empirical benchmark, the estimates of the three machine learners, and the weighted average-based indicator (products are grouped into categories for visualisation purposes only, Appendix~\ref{appendix:var_descr}).

Taken together, these results show that the machine learners rank products considerably more in line with the empirical benchmark than both the OLS model and the weighted average indicators. Nonetheless, while there is considerable agreement in ranks, it is clear that the P-DML models produce estimates that are not comparable to the benchmark in magnitude. This difference in scale may be expected, as both quantities measure different things: whereas the benchmark only captures the emissions embodied in producing one kg of product $p$, $\smash{\hat{\theta}}_p$ captures the change in total national emissions associated with an additional kg of exports of $p$, which also includes emissions from upstream suppliers and from complementary activities, such as power generation and transport, that expand together with these exports but are not fully absorbed by the controls. In addition, because exports typically make up only a fraction of a product's domestic output, export volumes act as a scaled-down proxy for the underlying production activity, which could further inflate the estimated per-kg effects.

\begin{figure*}[!htb]
    \centering
    \includegraphics[width=\linewidth]{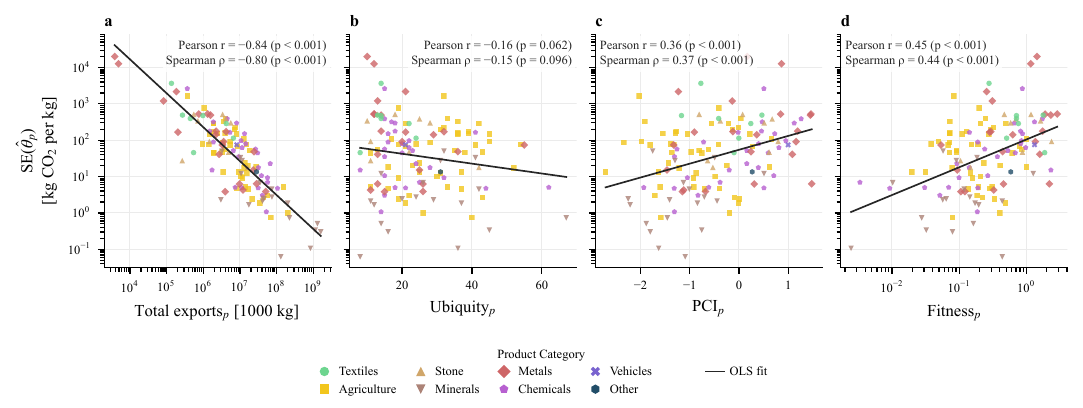}
    \caption{P-DML \var{product_characteristics_vs_standard_errors_learner_name} Standard Errors by Product Characteristics in \var{product_characteristics_vs_standard_errors_export_year}}
    \caption*{\textit{Note:} The vertical axis shows the standard error of $\smash{\hat{\theta}}_p$ (log scale) against the product's total exports (panel~a, log scale), ubiquity (b), product complexity index (c) and fitness (d, log scale); see Appendix~\ref{appendix:product_complexity}. Solid lines show OLS fits.}
    \label{fig:product_characteristics_vs_standard_errors}
\end{figure*}

For the best-fitting learner, ridge, about $\var{pct_sig_products}~\%$ of product estimates differ significantly from zero at the $\var{sig_products_sig_lvl}~\%$ significance level ($\var{pct_sig_products_bh}~\%$ with \cite{Benjamini.Hochberg1995} correction at a false discovery rate of $\var{sig_products_bh_fdr}~\%$). To examine the differences in the precision of these estimates, Figure~\ref{fig:product_characteristics_vs_standard_errors} plots the standard errors of the $\var{n_products_estimated}$ P-DML ridge estimates against four product characteristics in $\var{product_characteristics_vs_standard_errors_export_year}$: their size in the global export market (total exports$_p$), the number of specialised exporters of the product (ubiquity$_p$), its product complexity index (PCI$_p$), and its fitness complexity index (fitness$_p$). Appendix~\ref{appendix:product_complexity} outlines how these product characteristics are computed.

Panels~a and b reveal a strong relationship between a product's prominence in global trade and the statistical precision of its P-DML estimates. Specifically, products with lower total export volumes and lower ubiquity tend to exhibit substantially larger standard errors than products that are more widely traded. Analogously, more complex products with higher PCI and fitness values also tend to have larger standard errors (panels~c and d). These patterns may be explained by differences in the amount of identifying variation available across products. Products with lower export volumes and ubiquity are traded by relatively few countries, potentially resulting in limited treatment variation after conditioning on the covariates. As the precision of the P-DML estimates depends on this residual variation, sparsely traded products therefore yield considerably larger standard errors. 

\subsection{Semi-Synthetic Design}
\label{sec:synthetic_design}

To further evaluate the performance of P-DML, we test its ability to recover $\theta_p$ rankings using a semi-synthetic outcome $Y_{ct}^\mathrm{syn}$ that is generated using the data generating process described in equation~(\ref{eq:simulated_outcome}). Note that this exercise presents a stylised setting, in which the true product effects are set to equal the observed emission factors of \textcite{Sato2014} (i.e. $\theta_p \equiv \mathrm{CO}_{2p}^\mathrm{Sato}$), and the country confounders enter linearly.

\begin{figure*}[!htb]
    \centering
    \includegraphics[width=\linewidth]{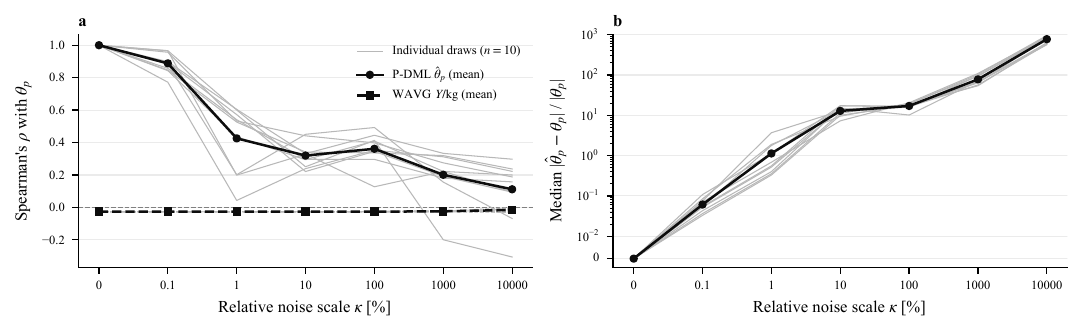}
    \caption{Recovery of the True Product Effects for Increasing Levels of Noise in the Semi-Synthetic Outcome}
    \captionsetup{style=figurenote}
    \caption*{\textit{Note:} Grey lines show the \var{n_monte_carlo_draws} individual noise draws and black lines their mean. The model without noise ($\kappa = 0$) is estimated once. Solid lines represent P-DML while dashed lines represent the export volume-based WAVG.} %
    \label{fig:noise_ladder_line_plots}
\end{figure*}

Table~\ref{tab:run_comparison_latex_table_monte_carlo_noise_ladder} compares P-DML ridge regression models that differ only in the amount of random noise added to the semi-synthetic outcome.\footnote{We use ridge regression for this comparison due to its lower computational cost relative to LightGBM.} The amount of noise is governed by the relative noise scale $\kappa$, defined as the standard deviation of the annual changes in the noise relative to that of the annual changes in the product signal $\sum_p \theta_p D_{ctp}$ within each country (see Appendix~\ref{appendix:synthetic_noise}). We consider \var{n_monte_carlo_noise_levels} noise levels, ranging from $\kappa = 0$, which adds no noise to the outcome, to $\kappa = 10{,}000\%$, at which the annual changes in the exponential noise are a hundred times as variable as those in the product signal. To mitigate the influence of any particular noise realisation on the evaluation of the estimator's performance, we estimate each noisy model using \var{n_monte_carlo_draws} independent noise draws. Each draw uses a different random seed, which also changes the assignment of countries to the cross-fitting folds. Each column of the table reports the mean of every statistic over these draws. Figure~\ref{fig:noise_ladder_line_plots} visualises the individual draws and their mean for two of these statistics: the Spearman rank correlation between the estimated and true product effects (panel~a), which measures how well P-DML recovers the ranking of the products, and the median relative deviation $|\hat{\theta}_p - \theta_p| / |\theta_p|$ (panel~b), which measures how well it recovers their magnitudes. For comparison, panel~a also shows the rank correlation between the true product effects and the WAVG with $Y_{ct}^\mathrm{syn}$ per kg of total exports as the target.

\input{tables/run_comparison_latex_table_monte_carlo_noise_ladder}

Unsurprisingly, in the idealised case without any noise, the P-DML ridge model reconstructs the true $\theta_p$ parameters perfectly: the estimates in column~(1) are effectively identical to the true parameters, in terms of both ranks and magnitudes. However, as the amount of random noise in the outcome increases, the ability of the P-DML estimates to recover the true parameters deteriorates. The WAVG, by contrast, contains virtually no information on the ranking of the true effects, regardless of the noise level. 

Notably, the P-DML rank correlation falls substantially at relative noise scales that are small compared to the variation in the product signal: on average, Spearman's $\rho$ drops to $\var{mc_noise_ladder_spearman_kappa_0_1pct}$ at $\kappa = 0.1\%$ and to $\var{mc_noise_ladder_spearman_kappa_1pct}$ at $\kappa = 1\%$. This sensitivity arises because the noise scale $\kappa$ is defined relative to the aggregate signal of all products combined, whereas $\theta_p$ is identified only from the variation in product $p$'s exports that is not explained by other products and controls. This product-specific signal is a small fraction of the aggregate, so the effective noise relative to each individual product effect is considerably larger than $\kappa$ suggests. The weighted average, by contrast, is virtually insensitive to this form of noise, since $\kappa$ is calibrated to the year-to-year variation in the product signal within countries, which is negligible compared to the cross-country differences in outcome levels that drive the weighted average.

Similarly, the magnitudes of the estimates deteriorate steadily (Figure~\ref{fig:noise_ladder_line_plots}b): the median relative deviation rises from $\var{mc_noise_ladder_relative_deviation_kappa_0_1pct}~\%$ at $\kappa = 0.1\%$ to $\var{mc_noise_ladder_relative_deviation_kappa_1pct}~\%$ at $\kappa = 1~\%$, and keeps increasing to $\var{mc_noise_ladder_relative_deviation_kappa_10000pct}~\%$ at $\kappa = 10{,}000~\%$. Nevertheless, even when the noise is too large for P-DML to recover the size of the product effects, its estimates still contain some information on their ranking. Note that because the ridge models are tuned separately for each noise draw, the selected penalty hyperparameter varies across specifications.

Overall, these findings demonstrate the potential of P-DML to recover meaningful product-level information from aggregate outcomes, while also revealing that its current implementation cannot fully reproduce the underlying product ranking at higher levels of unexplained noise in the outcome.

\section{General Discussion}
\label{sec:discussion}

In sum, we present a general procedure for deriving product-level information from international trade networks using debiased machine learning. While the method does not replace more comprehensive but costly methods like product life cycle analysis, it could serve as a viable approach to identify products with the largest impacts on the outcomes of interest, which can then further be examined with more exhaustive analyses. Especially for targets for which PLC analyses are practically infeasible, such as social or multidimensional sustainability outcomes, the P-DML method could serve as a valuable initial assessment tool to identify the products with the largest impact on the outcome. Below, we briefly restate the main advantages of the approach over existing methods, outline the remaining methodological challenges, and provide directions for future research. 

\subsection{Contributions and Implications}

First, although we apply our technique to emissions to demonstrate its utility over the weighted average-based method and to validate the resulting estimates with an external benchmark, the key advantage is that this framework can be extended to \textit{any outcome} for which country- or regional-level variation is observed. This could include more comprehensive sustainability targets such as the composite Environmental Performance Index (EPI) \parencite{Block.etal2024} or Social Progress Index (SPI) \parencite{Stern.etal2024}, which consist of many national subindicators of environmental and social performance, respectively. These more comprehensive targets enable the estimation of broader product sustainability impacts, either for specific EPI and SPI subcomponents or the aggregated indices as a whole. Moreover, using a country-level measure of economic growth or economic complexity as the target could even allow for the estimation of product complexity measures that are cleansed from covariation with national income and other confounders.

Next, since product complexity and relatedness measures are often calculated at the HS4- or 6-digit level in policy applications, it is crucial that the product sustainability impacts can be quantified at similar levels of sectoral resolution. While we implement the model at the 4-digit level, it can naturally be scaled to finer levels of product disaggregation when permitted by the available data. Likewise, any location-activity network could be used, including subnational or even firm-level settings, provided that sufficient variation exists in the outcome at that spatial scale.

Furthermore, the P-DML estimation crucially accounts for high-dimensional confounding factors. We argue that not properly accounting for both country characteristics and all other products a country exports results in severe endogeneity concerns in weighted average-based indicators.

Further, the DML-based procedure explicitly incorporates panel data, which results in improved statistical precision and efficiency over using cross-sectional data. Additionally, drawing on \textcite{Clarke.Polselli2026}, unobserved heterogeneity can be explicitly modelled through country fixed effects, thereby accounting for time-invariant characteristics, such as geography, cultural norms, or infrastructure, that may simultaneously affect exports and emissions. Finally, the properties of the DML estimator permit the construction of confidence intervals, which enable significance testing of the estimated product effects.

\subsection{Limitations, Extensions and Future Directions}

As discussed, the benchmark correlations of the learners presented above are only moderate in magnitude, which could be attributed to several factors. First, it is worth emphasising that the empirical model attempts to relate highly disaggregated, individual HS4-digit products to a highly noisy target (total national emissions). Given that the model never has access to information about the Sato emission factors, any positive association with this product life cycle-based benchmark could therefore be seen as a nontrivial indication of at least some degree of external validity of the estimates. In addition, the high dimensionality of the estimation problem relative to the limited number of country-year observations may contribute to the low statistical precision and limited statistical power of the estimates. Nonetheless, the ability to explicitly quantify this uncertainty remains an important advantage over conventional weighted average-based indicators, which provide no corresponding measure of statistical precision. Applying the approach to settings with more observations relative to the number of parameters (e.g. using firm-level data) may therefore yield considerably more precise estimates and greater statistical power.

Next, owing to the lack of global production data at high levels of sectoral resolution, this analysis relies on trade data instead. As a result, production that is domestically consumed is not directly captured by the models, and might therefore partially distort the estimates. Still, \textcite{Saltarelli.etal2020} argue that exports constitute a strong proxy for domestic production, particularly for tangible goods. In addition, by controlling for total domestic consumption, the model at least partially accounts for production that is not exported, albeit at an aggregate level. Nonetheless, this distinction between exports and production complicates the external validation of the estimates, as the \citeauthor{Sato2014} benchmark captures \textit{production-based}, cradle-to-gate emission factors, whereas P-DML relies on \textit{exports} and national emissions. Hence, for products with a strong correspondence between production and subsequent export, the estimates might correlate strongly with the production-based benchmark. In contrast, for downstream products embedded in long and complex global value chains, this relationship may weaken considerably, as a substantial share of the associated emissions may have been generated outside the final exporting country. This interpretation is consistent with the positive connection between product complexity and the P-DML standard errors shown in Figure~\ref{fig:product_characteristics_vs_standard_errors}.

These discrepancies between the P-DML estimands and the available benchmark further complicate the assessment of the validity of the final estimates. Regardless, while imperfect, the empirical benchmark provides a useful reference for evaluating the estimates, whereas suitable benchmarks for broader or less tangible outcomes, such as composite environmental performance or social progress, are often unavailable altogether.

Furthermore, the partially linear model presented in this analysis assumes that the treatment effect of each product is linear and homogeneous across countries. This assumption simplifies the analysis since we estimate a single $\theta_p$ for each product, representing its global average treatment effect on the outcome. Nevertheless, this assumption could be relaxed in subsequent analyses by adopting a fully interactive specification, in which the treatments enter the nuisance function, i.e. $g_p(D_{ctp}, \symbfit{X}_{ctp})$, thereby allowing for interactions between treatments and confounders \parencite{Chernozhukov.etal2018}. For instance, the effect of exporting a product may be (nonlinearly) dependent on the level of productive efficiency or technological sophistication of the country. A simpler approach for introducing country- or time-heterogeneity in the product effects would be to estimate the model separately for subsamples of countries or time periods. 

Additionally, the identification of $\theta_p$ relies on the assumption that, conditional on the controls and fixed effects, the remaining variation in exports is as good as random. Residual endogeneity, for instance due to unobserved time-varying factors that jointly affect a country's export portfolio and its emissions, cannot be fully ruled out. The procedure could be extended to a partially linear instrumental variable model within the DML framework \parencite{Baiardi.etal2026}, but this requires instruments that vary at the country-year-product level and plausibly affect the outcome only through exports, which are difficult to construct for hundreds of products simultaneously.

Other remaining avenues for future research are testing hybrid learning strategies that use different machine learning algorithms to estimate each nuisance function, and jointly tuning the hyperparameters across groups of products. Furthermore, given that the procedure can be used to estimate hundreds or even thousands of product-level treatment effects simultaneously, adjustments for multiple testing are necessary when interpreting the statistical significance of the estimates. Lastly, future studies could incorporate year fixed effects and additional controls on country-product relatedness to strengthen the estimation of the treatment nuisance function, or reduce the dimensionality of the product controls through sectoral aggregation or principal component analysis.

\section{Conclusion}
\label{sec:conclusion}

This paper proposes a trade-based Product-level Debiased Machine Learning (P-DML) approach to estimate product-level (sustainability) indicators from aggregate outcomes. 

Compared to existing approaches, the method can be applied to any outcome observed at the country level, operates at high sectoral resolution, accounts for high-dimensional confounding by country characteristics and co-exported products, exploits panel variation, and quantifies the uncertainty of each product estimate. Applied to national CO$_2$ emissions, the ridge and LightGBM estimates rank products considerably more in line with a life cycle-based emission benchmark than OLS and the weighted average indicators, and in a semi-synthetic setting P-DML recovers the true product ranking where the weighted average does not. As such, P-DML provides a flexible approach for ranking products across a wide range of dimensions, without capturing spurious associations among country-level characteristics. In doing so, it opens new possibilities for integrating granular product-level information into fine-grained economic complexity and trade diversification analyses. 

%% file: tables/run_comparison_latex_table_learners.tex
\begin{table*}[!htb]
\caption{P-DML Learning Algorithm Comparison}
\label{tab:run_comparison_latex_table_learners}
\small
\resizebox{\ifdim\width>\textwidth\textwidth\else\width\fi}{!}{%
\begin{threeparttable}
\begin{tabular}{lrrrrr}
\toprule
\multicolumn{1}{c}{ } & \multicolumn{3}{c}{P-DML Learner} & \multicolumn{2}{c}{Weighted average} \\
\cmidrule(l{3pt}r{3pt}){2-4}
\cmidrule(l{3pt}r{3pt}){5-6}
 & \multicolumn{1}{c}{OLS} & \multicolumn{1}{c}{Ridge} & \multicolumn{1}{c}{LightGBM} & \multicolumn{1}{c}{WAVG $Y/\mathrm{GDP}$} & \multicolumn{1}{c}{WAVG $Y/\mathrm{kg}$} \\
Property & \multicolumn{1}{c}{(1)} & \multicolumn{1}{c}{(2)} & \multicolumn{1}{c}{(3)} & \multicolumn{1}{c}{(4)} & \multicolumn{1}{c}{(5)} \\
\midrule
\textit{Model fit}\textsuperscript{a} &  &  &  &  &  \\
Median RMSE $\ell_p(\cdot)$ & $6.12 \times 10^{8}$ & $\mathbf{3.52 \times 10^{7}}$ & $4.36 \times 10^{7}$ & --- & --- \\
Median RMSE $m_p(\cdot)$ & $9.64 \times 10^{5}$ & $\mathbf{2.74 \times 10^{4}}$ & $2.81 \times 10^{4}$ & --- & --- \\
Median $\mathrm{SE}(\hat{\theta}_p)$ & 59.5 & \textbf{47.9} & 69.4 & --- & --- \\
\addlinespace[0.5em]
\textit{Benchmark validation}\textsuperscript{b} &  &  &  &  &  \\
Pearson's $r$\textsuperscript{c} & $\mathbf{0.232^{***}}$ & $0.198^{**}$ & $0.216^{**}$ & $-0.170^{*}$ & $0.067$ \\
Spearman's $\rho$\textsuperscript{c} & $0.088$ & $0.423^{***}$ & $\mathbf{0.463^{***}}$ & $-0.041$ & $0.199^{**}$ \\
Kendall's $\tau_b$ & 0.0681 & $0.287^{***}$ & $\mathbf{0.312^{***}}$ & -0.0329 & $0.133^{**}$ \\
Weighted Kendall's $\tau_w$ & 0.233 & 0.487 & \textbf{0.494} & -0.185 & 0.0807 \\
Mean absolute rank deviation & 39.8 & \textbf{30.3} & 30.4 & 43.5 & 37.6 \\
Root mean squared rank deviation & 50.3 & 40 & \textbf{38.6} & 53.7 & 47.1 \\
Median relative benchmark deviation\textsuperscript{d} & 55.3 & \textbf{34.2} & 60.8 & --- & --- \\
\addlinespace[0.5em]
\midrule
\textit{Treatments \& controls} &  &  &  &  &  \\
Treatments (products) & 129 & 129 & 129 & 129 & 129 \\
Country controls ($\symbfit{W}_{ct}$) & 5 & 5 & 5 & 0 & 0 \\
Product controls ($\symbfit{D}_{ct}^{-p}$) & 1044 & 1044 & 1044 & 0 & 0 \\
Country FE & $\checkmark$ & $\checkmark$ & $\checkmark$ & \ding{55} & \ding{55} \\
\midrule
\textit{DML} &  &  &  &  &  \\
Countries\textsuperscript{e} & 132 & 132 & 132 & 23-107 & 23-113 \\
Years & 27 & 27 & 27 & 24-29 & 24-29 \\
Observations per treatment & 3168 & 3168 & 3168 & --- & --- \\
Learner & OLS & Ridge & LightGBM & --- & --- \\
Panel approach & FD exact & FD exact & FD exact & Temporal avg. & Temporal avg. \\
Cross-fitting folds & 5 & 5 & 5 & --- & --- \\
Cross-fitting repetitions & 5 & 5 & 5 & --- & --- \\
\bottomrule
\end{tabular}
\begin{tablenotes}
\item[] \scriptsize \textit{Notes}:
\item[a] \scriptsize Median model fit statistics across treatments (products). Standard errors clustered at country-level.
\item[b] \scriptsize The benchmark correspondence metrics are computed on the 129 products for which a granular Sato (2014) emission intensity is available.
\item[c] \scriptsize Benchmark correlations compare each model's estimate or WAVG indicator with the benchmark. Significance levels are: $^{*}p<0.10$, $^{**}p<0.05$, and $^{***}p<0.01$.
\item[d] \scriptsize Benchmark deviations equal the estimate $-$ benchmark; the median relative benchmark deviation is the median over products of $|\mathrm{estimate} - \mathrm{benchmark}| / |\mathrm{benchmark}|$. They are omitted for WAVG indicators, whose units are those of their country outcome.
\item[e] \scriptsize Only countries for which $\mathrm{RCA}_{ctp} \ge 1$ are used to calculate WAVG indicators.
\end{tablenotes}
\end{threeparttable}
}
\end{table*}

%% file: tables/run_comparison_latex_table_monte_carlo_noise_ladder.tex
\begin{table*}[!htb]
\caption{P-DML Ridge Models With Increasingly Noisy Outcomes, Averaged Over Noise Draws}
\label{tab:run_comparison_latex_table_monte_carlo_noise_ladder}
\small
\resizebox{\ifdim\width>\textwidth\textwidth\else\width\fi}{!}{%
\begin{threeparttable}
\begin{tabular}{lrrrrrrr}
\toprule
\multicolumn{1}{c}{ } & \multicolumn{7}{c}{P-DML ridge model (mean over noise draws)} \\
\cmidrule(l{3pt}r{3pt}){2-8}
Property & \multicolumn{1}{c}{(1)} & \multicolumn{1}{c}{(2)} & \multicolumn{1}{c}{(3)} & \multicolumn{1}{c}{(4)} & \multicolumn{1}{c}{(5)} & \multicolumn{1}{c}{(6)} & \multicolumn{1}{c}{(7)} \\
\midrule
\textit{Model fit}\textsuperscript{a} &  &  &  &  &  &  &  \\
Median RMSE $\ell_p(\cdot)$ & $\mathbf{1.54 \times 10^{6}}$ & $1.63 \times 10^{6}$ & $7.06 \times 10^{6}$ & $1.28 \times 10^{7}$ & $1.79 \times 10^{7}$ & $1.23 \times 10^{8}$ & $1.22 \times 10^{9}$ \\
Median RMSE $m_p(\cdot)$ & $1.05 \times 10^{6}$ & $1.06 \times 10^{6}$ & $9.21 \times 10^{5}$ & $5.47 \times 10^{4}$ & $3.31 \times 10^{4}$ & $2.84 \times 10^{4}$ & $\mathbf{2.83 \times 10^{4}}$ \\
Median $\mathrm{SE}(\hat{\theta}_p)$ & $\mathbf{3.76 \times 10^{-6}}$ & 0.0673 & 0.811 & 15.7 & 21 & 115 & $1.14 \times 10^{3}$ \\
\addlinespace[0.5em]
\textit{Benchmark validation}\textsuperscript{b} &  &  &  &  &  &  &  \\
Pearson's $r$\textsuperscript{c} & $\mathbf{1.000^{***}}$ & $0.562^{***}$ & $0.049^{**}$ & $0.223^{***}$ & $0.231^{***}$ & $0.116^{**}$ & $0.084^{*}$ \\
Spearman's $\rho$\textsuperscript{c} & $\mathbf{1.000^{***}}$ & $0.888^{***}$ & $0.426^{***}$ & $0.320^{***}$ & $0.362^{***}$ & $0.201^{**}$ & $0.112^{**}$ \\
Kendall's $\tau_b$ & $\mathbf{1.000^{***}}$ & $0.816^{***}$ & $0.339^{***}$ & $0.223^{***}$ & $0.257^{***}$ & $0.140^{***}$ & $0.076^{**}$ \\
Weighted Kendall's $\tau_w$ & $\mathbf{1.000}$ & $0.865$ & $0.494$ & $0.461$ & $0.481$ & $0.303$ & $0.249$ \\
Mean absolute rank deviation & \textbf{0} & 8.01 & 28.6 & 33.9 & 32.4 & 37 & 39.6 \\
Root mean squared rank deviation & \textbf{0} & 16.9 & 39.4 & 43.4 & 42 & 46.9 & 49.4 \\
Median relative benchmark deviation\textsuperscript{d} & $\mathbf{2.86 \times 10^{-6}}$ & 0.0612 & 1.13 & 12.9 & 17.1 & 78 & 773 \\
\midrule
\textit{Outcome} &  &  &  &  &  &  &  \\
Noise distribution & Exp & Exp & Exp & Exp & Exp & Exp & Exp \\
Relative noise scale $\kappa$\textsuperscript{e} & 0\% & 0.1\% & 1\% & 10\% & 100\% & 1{,}000\% & 10{,}000\% \\
Noise draws\textsuperscript{f} & 1 & 10 & 10 & 10 & 10 & 10 & 10 \\
\addlinespace[0.5em]
\midrule
\textit{Treatments \& controls} &  &  &  &  &  &  &  \\
Treatments (products) & 129 & 129 & 129 & 129 & 129 & 129 & 129 \\
Country controls ($\symbfit{W}_{ct}$) & 5 & 5 & 5 & 5 & 5 & 5 & 5 \\
Product controls ($\symbfit{D}_{ct}^{-p}$) & 1044 & 1044 & 1044 & 1044 & 1044 & 1044 & 1044 \\
Country FE & $\checkmark$ & $\checkmark$ & $\checkmark$ & $\checkmark$ & $\checkmark$ & $\checkmark$ & $\checkmark$ \\
\midrule
\textit{DML} &  &  &  &  &  &  &  \\
Countries & 132 & 132 & 132 & 132 & 132 & 132 & 132 \\
Years & 27 & 27 & 27 & 27 & 27 & 27 & 27 \\
Observations per treatment & 3168 & 3168 & 3168 & 3168 & 3168 & 3168 & 3168 \\
Learner & Ridge & Ridge & Ridge & Ridge & Ridge & Ridge & Ridge \\
Panel approach & FD exact & FD exact & FD exact & FD exact & FD exact & FD exact & FD exact \\
Cross-fitting folds & 5 & 5 & 5 & 5 & 5 & 5 & 5 \\
Cross-fitting repetitions & 5 & 5 & 5 & 5 & 5 & 5 & 5 \\
\bottomrule
\end{tabular}
\begin{tablenotes}
\item[] \scriptsize \textit{Notes}:
\item[a] \scriptsize Median model fit statistics across treatments (products). Standard errors clustered at country-level.
\item[b] \scriptsize The benchmark correspondence metrics are computed on the 129 products for which a granular Sato (2014) emission intensity is available.
\item[c] \scriptsize Benchmark correlations compare each model's estimate with the benchmark. Significance stars use the median $p$-value over the noise draws, i.e. a significance level is marked when at least half of the draws reach it: $^{*}p<0.10$, $^{**}p<0.05$, and $^{***}p<0.01$.
\item[d] \scriptsize Benchmark deviations equal the estimate $-$ benchmark; the median relative benchmark deviation is the median over products of $|\mathrm{estimate} - \mathrm{benchmark}| / |\mathrm{benchmark}|$. They are omitted for WAVG indicators, whose units are those of their country outcome.
\item[e] \scriptsize The relative noise scale $\kappa$ is the standard deviation of annual changes in the additive noise relative to the standard deviation of annual changes in the product signal $\sum_p \theta_p D_{ctp}$, calibrated within each country and expressed as a percentage (see Appendix~\ref{appendix:synthetic_noise}).
\item[f] \scriptsize Each column reports the mean of every statistic over the independent noise draws at the given relative noise scale $\kappa$; without noise ($\kappa = 0$) the model is estimated once. 
\end{tablenotes}
\end{threeparttable}
}
\end{table*}

%% file: acknowledgements.tex
We are grateful to Karolien De Bruyne, Wouter Bam, César Hidalgo, Philipp Bach, Flavio Pinheiro, Peter Teirlinck, Stijn Vanormelingen, Jad Beyhum, Annalivia Polselli, and Paul Clarke for enriching discussions and valuable comments on this work. 

%% file: appendix.tex
\section{Variable Descriptions and Sources}
\label{appendix:var_descr}

\input{tables/variable_overview_table}

In the empirical setting, the P-DML models use national CO$_2$ from the Global Carbon Budget as the outcome $Y_{ct}$ (Table~\ref{tab:variable_overview_table}). The two WAVG indicators instead use (i) the carbon intensity of GDP (in kg CO$_2$ per 2021 PPP \$ of GDP) from the World Development Indicators \parencite{TheWorldBank2026}, and (ii) the same Global Carbon Budget emissions divided by the country's total export quantity $Q_{ct} = \sum_{p} Q_{ctp}$, summed over all HS4 products (in kg CO$_2$ per kg exported). In the semi-synthetic setting, the P-DML models use the outcome $Y_{ct}^\mathrm{syn}$ defined in equation~(\ref{eq:simulated_outcome}), whereas the WAVGs use $Y_{ct}^\mathrm{syn} / Q_{ct}$ (in kg CO$_2$ per kg exported).

Products are grouped into categories for visualisation purposes only (Table~\ref{tab:sector_hs_sections}). 

\input{tables/sector_hs_sections}

\section{\texorpdfstring{\textcite{Sato2014}}{Sato (2014)} Empirical Product Emissions Benchmark}
\label{appendix:sato_granularity}

\begin{figure}[H]
    \centering
    \includegraphics[width=\linewidth]{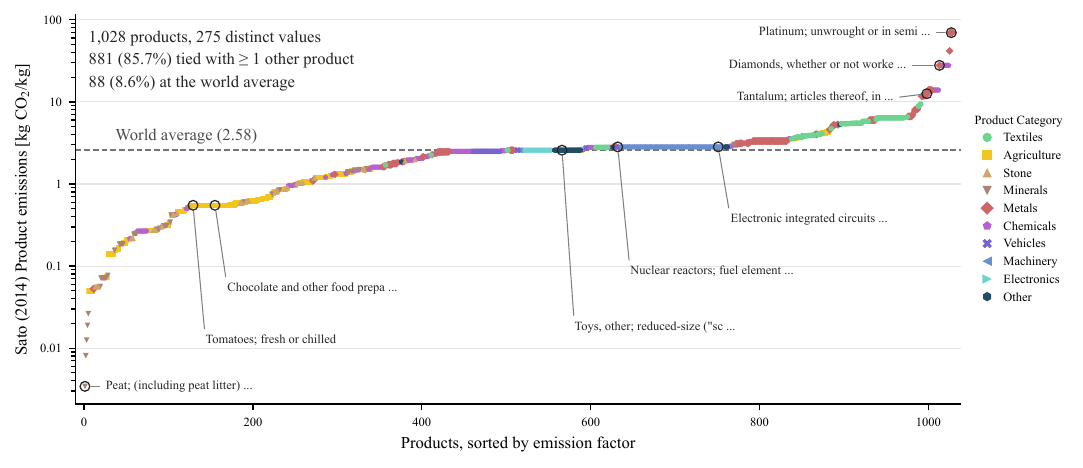}
    \caption{Distribution and Resolution of the Product Emission Factor Benchmark of \textcite{Sato2014}}
    \caption*{\textit{Note:} Products are sorted by their emission factor (log scale), with colours indicating the product category. The dashed line marks the imputed world average. Labelled points are example products.}
    \label{fig:sato_granularity}
\end{figure}

Figure~\ref{fig:sato_granularity} shows the product emission factors of \textcite{Sato2014} (on a log-scale), sorted from lowest to highest emission factor. Flat lines in this figure denote products that got the exact same emission factor assigned, reflecting a low effective resolution of the benchmark. For instance, all machinery products received an identical emission factor. 

\section{Noise in the Semi-Synthetic Outcome}
\label{appendix:synthetic_noise}

The noise term $e_{ct}$ in equation~(\ref{eq:simulated_outcome}) is drawn independently across country-years as
\begin{equation}
    e_{ct} = a_c\,\varepsilon_{ct}, \qquad \varepsilon_{ct} \overset{\mathrm{iid}}{\sim} \operatorname{Exp}(1),
\end{equation}
so that the noise is strictly positive and the simulated emissions remain positive. Since $\mathbb{E}[e_{ct}] = a_c$ is constant within a country, the non-zero mean is removed by first-differencing, and $\theta_p$ remains the effect of exports on the conditional mean of $Y_{ct}^\mathrm{syn}$. The country-specific scale $a_c$ is calibrated against the variation in the product signal $S_{ct} = \sum_p \theta_p D_{ctp}$ that is used for estimation after first-differencing:
\begin{equation}
    a_c = \kappa\,\frac{\operatorname{SD}_c(\Delta S_{ct})}{\sqrt{2}},
\end{equation}
where $\Delta$ denotes the change between consecutive years and $\operatorname{SD}_c$ the standard deviation within country $c$. Because $\operatorname{Var}(e_{ct}) = a_c^2$ and the draws are independent over time, $\operatorname{SD}(\Delta e_{ct}) = \sqrt{2}\,a_c = \kappa\,\operatorname{SD}_c(\Delta S_{ct})$. The relative noise scale $\kappa$ thus equals the ratio of the standard deviation of annual noise changes to that of annual product-signal changes, and is identical for every country. Note that this is a ratio of standard deviations, so the noise variance equals $\kappa^2$ times the product-signal variance, and that it excludes the country component $f(\symbfit{W}_{ct})$. Calibrating $a_c$ per country, rather than on the pooled changes of all countries, prevents the noise from being negligible for large exporters and dominant for small exporters, whose product signal varies little in absolute terms. Countries with fewer than two consecutive-year observations, which do not enter the first-differenced estimation, receive the median country scale. Finally, all specifications rescale the same standard exponential draws $\varepsilon_{ct}$, so the models in Table~\ref{tab:run_comparison_latex_table_monte_carlo_noise_ladder} differ only in $\kappa$.

\section{Hyperparameter Tuning}
\label{appendix:hyperparameters}

Table~\ref{tab:run_comparison_latex_table_learners_hyperparams} displays the hyperparameter tuning grids of the three main learning algorithms presented in Table~\ref{tab:run_comparison_latex_table_learners}. %

\input{tables/run_comparison_latex_table_learners_hyperparams}

\section{Model Performance Metrics}
\label{appendix:model_performance_metrics}

\subsection{Goodness of Fit}

The predictive performance of the learners is evaluated using the out-of-fold root mean squared error per cross-fit repetition. 

First, for each cross-fit repetition $r$ in the model of treatment $p$, the root mean squared error is computed as 
\begin{equation}
    \mathrm{RMSE}_{p}^{(\ell, r)} = \sqrt{\frac{1}{|\mathcal{O}_p|} \sum_{(c,t) \in \mathcal{O}_p}(\Delta {Y}_{ct} - \hat{\ell}_{ctp}^{(r)})^2}, 
\end{equation}
and 
\begin{equation}
    \mathrm{RMSE}_{p}^{(m, r)} = \sqrt{\frac{1}{|\mathcal{O}_p|} \sum_{(c,t) \in \mathcal{O}_p}(\Delta {D}_{ctp} - \hat{m}_{ctp}^{(r)})^2}
\end{equation}
where $\Delta Y_{ct} = Y_{ct} - Y_{c,t-1}$ and $\Delta D_{ctp} = D_{ctp} - D_{c,t-1,p}$ are the first-differenced outcome and treatment, $\mathcal{O}_{p}$ are the country-year observations available in the model for treatment $p$, and $\hat{\ell}_{ctp}^{(r)}$ and $\hat{m}_{ctp}^{(r)}$ are the out-of-fold predictions of the nuisance functions $\ell_p(\cdot)$ and $m_p(\cdot)$ for observation $(c,t)$, obtained from learners trained on the folds that do not contain country $c$. 

These RMSEs are then averaged over the $R_\mathrm{CF}$ cross-fit repetitions as 
\begin{equation}
    \overline{\mathrm{RMSE}}_p^{(\ell)} = \frac{1}{R_\mathrm{CF}} \sum_{r = 1}^{R_\mathrm{CF}} \mathrm{RMSE}_p^{(\ell, r)}, \qquad \text{and} \qquad \overline{\mathrm{RMSE}}_p^{(m)} = \frac{1}{R_\mathrm{CF}} \sum_{r = 1}^{R_\mathrm{CF}} \mathrm{RMSE}_p^{(m, r)}.
\end{equation}

Finally, to obtain a single metric for each learner, we take the median prediction errors across products as
\begin{equation}
    \mathrm{median \ RMSE \ } \ell_p(\cdot) = \operatorname{median}_p\!\left(\overline{\mathrm{RMSE}}_p^{(\ell)}\right), 
\end{equation}
and
\begin{equation}
    \qquad \mathrm{median \ RMSE \ } m_p(\cdot) = \operatorname{median}_p\!\left(\overline{\mathrm{RMSE}}_p^{(m)}\right).
\end{equation}

\subsection{Benchmark Validation}
\label{appendix:benchmark_validation}

The external validity of the estimated $\hat{\theta}_p$ parameters is evaluated by comparing them to the external empirical benchmark of \textcite{Sato2014}. The metrics below are used to quantify the agreement between a product-level P-DML or WAVG estimate (here denoted by the vector $\symbfit{a} = [a_p]$ of length $P$) and the benchmark (denoted by the vector $\symbfit{b} = [b_p]$). 

The Pearson correlation, denoted by
\begin{equation}
    r(\symbfit{a}, \symbfit{b}) = \frac{\sum_{p} (a_p - \bar{a})(b_p - \bar{b})}{\sqrt{\sum_{p} (a_p - \bar{a})^2} \sqrt{\sum_{p} (b_p - \bar{b})^2}}
\end{equation}
captures the linear association between the estimate and the benchmark in levels, while the Spearman rank correlation, denoted by
\begin{equation}
    \rho(\symbfit{a}, \symbfit{b}) = r(\operatorname{rank}(\symbfit{a}), \operatorname{rank}(\symbfit{b}))
\end{equation}
captures the monotone association between the estimate and the benchmark. Ranks are assigned in descending order, such that $\operatorname{rank}(a_p) = 1$ for the product with the largest $a_p$, and tied products receive the average of the positions they occupy.

Kendall's $\tau_b$ measures the concordance of product pairs, adjusted for ties, and is defined as
\begin{equation}
\tau_b(\symbfit{a}, \symbfit{b})
=
\frac{C-D}
{\sqrt{(C+D+T_a)(C+D+T_b)}},
\end{equation}
where $C$ and $D$ denote the numbers of concordant and discordant product pairs, respectively, while $T_a$ denotes the number of pairs tied only in $a_p$ and $T_b$ the number tied only in $b_p$. A pair of products $p$ and $q$ is concordant if $(a_p-a_q)(b_p-b_q)>0$ and discordant if $(a_p-a_q)(b_p-b_q)<0$. Kendall's $\tau_b$ ranges from $-1$ to $1$, with larger values indicating stronger ordinal agreement.

The weighted Kendall's $\tau$ extends this measure by assigning greater importance to pairwise comparisons involving highly ranked products. We use the additive hyperbolic weighting scheme of \textcite{Vigna2015} and define the weighted Kendall's $\tau_w$ as
\begin{equation}
\tau_w(\symbfit{a}, \symbfit{b})
=
\frac{1}{2}\left[\tau_w^{a}(\symbfit{a}, \symbfit{b})+\tau_w^{b}(\symbfit{a}, \symbfit{b})\right],
\end{equation}
with
\begin{equation}
\tau_w^{z}(\symbfit{a}, \symbfit{b})
=
\frac{\sum_{p<q} w^{z}_{pq}\,\operatorname{sgn}(a_p-a_q)\operatorname{sgn}(b_p-b_q)}
{\sqrt{\sum_{p<q} w^{z}_{pq}\,\operatorname{sgn}(a_p-a_q)^2}\,\sqrt{\sum_{p<q} w^{z}_{pq}\,\operatorname{sgn}(b_p-b_q)^2}},
\end{equation}
and 
\begin{equation}
    w^{z}_{pq}=\frac{1}{\pi^{z}_p}+\frac{1}{\pi^{z}_q},
\end{equation}
where $z\in\{a, b\}$ and $\pi^{a}_p\in\{1,\dots,P\}$ denotes the position of product $p$ when products are sorted in decreasing order of $a_p$, with ties broken by $b_p$ (and vice versa for $\pi^{b}_p$). Each product pair is thus weighted by the sum of the inverse positions of its two products, giving greater importance to concordance and discordance involving highly ranked products. Averaging over both rankings treats the estimate and the benchmark symmetrically. Pairs tied in either variable contribute zero to the numerator, while the denominator separately adjusts for ties in each variable. When all pair weights are equal, $\tau_w$ reduces to Kendall's $\tau_b$. Like $\tau_b$, the weighted Kendall's $\tau$ ranges from $-1$ to $1$, with larger values indicating stronger ordinal agreement, particularly among the highest-ranked products.

Next, the mean absolute rank deviation 
\begin{equation}
    \mathrm{MARD}(\symbfit{a}, \symbfit{b}) = \frac{1}{P} \sum_p |\operatorname{rank}(a_p) - \operatorname{rank}(b_p)|
\end{equation}
measures the average displacement in rank positions, and the root mean squared rank deviation 
\begin{equation}
    \mathrm{RMSRD}(\symbfit{a}, \symbfit{b}) = \sqrt{\frac{1}{P} \sum_p (\operatorname{rank}(a_p) - \operatorname{rank}(b_p))^2}
\end{equation}
is the quadratic counterpart of MARD, which penalises larger displacements more.

Lastly, the median relative benchmark deviation
\begin{equation}
    \label{median_relative_deviation}
    \mathrm{MRD}(\symbfit{a}, \symbfit{b}) = \operatorname{median}_p \left(\frac{|a_p - b_p|}{|b_p|}\right)
\end{equation}
measures the typical deviation of the estimate from the benchmark relative to the benchmark's magnitude. Unlike mean absolute deviation metrics, it is unit-free and robust to the extreme deviations of a few products. It is not computed for WAVG indicators, as the WAVG scores do not share the benchmark's units or scale.

\section{Product Complexity Measures}
\label{appendix:product_complexity}

Both product complexity measures are derived from the binary country-product specialisation matrix $M_{ctp}$, whose elements equal $1$ if $\mathrm{RCA}_{ctp} \geq 1$ and $0$ otherwise. The revealed comparative advantage (RCA) of country $c$ in product $p$ in year $t$ is defined as
\begin{equation}
    \mathrm{RCA}_{ctp} = \frac{E_{ctp} / \sum_{p^\prime} E_{ctp^\prime}}{\sum_{c^\prime} E_{c^\prime tp} / \sum_{c^\prime,p^\prime} E_{c^\prime tp^\prime}},
\end{equation}
where $E_{ctp}$ denotes the export value of product $p$ by country $c$ in year $t$ in $1000$ USD \parencite{Balassa1965}. Country diversity and product ubiquity are defined as $M_{ct} = \sum_p M_{ctp}$ and $M_{pt} = \sum_c M_{ctp}$, respectively.

The Product Complexity Index (PCI) of \textcite{Hidalgo.Hausmann2009} is obtained from the eigenvector $\symbfit{v}_t$ associated with the second-largest eigenvalue of the matrix
\begin{equation}
    M_{pp^\prime t} = \frac{1}{M_{pt}}\sum_c \frac{M_{ctp}M_{ctp^\prime}}{M_{ct}},
    \qquad
    \mathrm{PCI}_{pt} = \frac{v_{pt} - \bar{v}_t}{\operatorname{SD}(\symbfit{v}_t)}.
\end{equation}
The eigenvector is oriented such that higher PCI values indicate greater product complexity.

Alternatively, the Fitness-complexity algorithm of \textcite{Tacchella.etal2012} jointly estimates country fitness $F_{ct}$ and product complexity $F_{pt}$ through the nonlinear iterations
\begin{equation}
    \widetilde{F}_{ct}^{(n)} = \sum_p M_{ctp} F_{pt}^{(n-1)},
    \qquad
    \widetilde{F}_{pt}^{(n)} = \left(\sum_c \frac{M_{ctp}}{F_{ct}^{(n-1)}}\right)^{-1},
\end{equation}
where both quantities are initialised at unity and normalised by their respective cross-sectional means after each iteration. The resulting product-level score $F_{pt}$ assigns greater complexity to products exported predominantly by high-fitness countries.

%% file: tables/variable_overview_table.tex
\begin{table}[H]

\caption{Overview of variables used in the empirical analysis}
\label{tab:variable_overview_table}
\resizebox{\ifdim\width>\linewidth\linewidth\else\width\fi}{!}{
\begin{threeparttable}
\begin{tabular}[t]{lll}
\toprule
Variable & Level & Source\\
\midrule
\addlinespace[0.3em]
\multicolumn{3}{l}{\textbf{Treatment ($D_{ctp}$)}}\\
\hspace{1em}Exports of product p by country c [1000 kg] & $ctp$ & CEPII BACI\\
\addlinespace[0.3em]
\multicolumn{3}{l}{\textbf{Outcome ($Y_{ct}$)}}\\
\hspace{1em}CO2 emissions excl. land-use change [1000 kg] & $ct$ & Global Carbon Budget\\
\addlinespace[0.3em]
\multicolumn{3}{l}{\textbf{Country-level controls ($\symbfit{W}_{ct}$)}}\\
\hspace{1em}Economic Complexity Index & $ct$ & Calculated from BACI\\
\hspace{1em}Log Energy intensity of GDP [kWh/2011 int dollar] & $ct$ & U.S. Energy Information Administration (2025), OWID\\
\hspace{1em}Renewable energy [\% of total energy consumption] & $ct$ & World Bank WDI\\
\hspace{1em}Log Population total [persons] & $ct$ & World Bank WDI\\
\hspace{1em}Log Final consumption expenditure [2015 USD] & $ct$ & World Bank WDI\\
\addlinespace[0.3em]
\multicolumn{3}{l}{\textbf{Product-level benchmark (validation)}}\\
\hspace{1em}Product CO2 emission factor (Sato, 2014) [kg CO2/kg of product] & $p$ & Sato (2014)\\
\bottomrule
\end{tabular}
\end{threeparttable}}
\end{table}

%% file: tables/sector_hs_sections.tex
\begin{table}[!h]

\caption{\label{tab:sector_hs_sections}HS Sections Included within each Product Category}
\fontsize{9}{11}\selectfont
\begin{tabular}[t]{ll}
\toprule
Category$_p$ & HS Section$_p$\\
\midrule
Agriculture & 01-04, 08-10\\
Chemicals & 06-07\\
Electronics & 18\\
Machinery & 16\\
Metals & 14-15\\
\addlinespace
Minerals & 05\\
Other & 19-21\\
Stone & 13\\
Textiles & 11-12\\
Unspecified & 22\\
\addlinespace
Vehicles & 17\\
\bottomrule
\end{tabular}
\end{table}

%% file: tables/run_comparison_latex_table_learners_hyperparams.tex
\begin{table*}[!htb]
\caption{P-DML Learner Hyperparameter Tuning Grids}
\label{tab:run_comparison_latex_table_learners_hyperparams}
\small
\resizebox{\ifdim\width>\textwidth\textwidth\else\width\fi}{!}{%
\begin{threeparttable}
\begin{tabular}{llp{0.16\textwidth}p{0.16\textwidth}p{0.3\textwidth}}
\toprule
 & & \multicolumn{2}{c}{Candidate values} & \\
\cmidrule(l{3pt}r{3pt}){3-4}
Learner & Hyperparameter & \multicolumn{1}{r}{Outcome $\ell_p(\cdot)$} & \multicolumn{1}{r}{Treatment $m_p(\cdot)$} & Description \\
\midrule
OLS & None & \raggedleft --- & \raggedleft --- & \raggedright No hyperparameters to tune \tabularnewline
\addlinespace[0.5em]
Ridge & Tuning candidates & \raggedleft 13 & \raggedleft 10 & \raggedright Candidate configurations evaluated \tabularnewline
 & Penalty ($\alpha$) & \raggedleft $10^{3}$, $10^{4}$, $2 \times 10^{4}$, $3 \times 10^{4}$, $5 \times 10^{4}$, $7 \times 10^{4}$, $10^{5}$, $1.5 \times 10^{5}$, $2 \times 10^{5}$, $3 \times 10^{5}$, $5 \times 10^{5}$, $10^{6}$, $10^{7}$ & \raggedleft $10^{2}$, $10^{3}$, $3 \times 10^{3}$, $10^{4}$, $3 \times 10^{4}$, $10^{5}$, $3 \times 10^{5}$, $10^{6}$, $10^{7}$, $10^{9}$ & \raggedright L2 penalty on the coefficients \tabularnewline
\addlinespace[0.5em]
LightGBM & Tuning candidates & \raggedleft 20 & \raggedleft 24 & \raggedright Candidate configurations evaluated \tabularnewline
 & Boosting iterations & \raggedleft 25, 50, 75, 100, 150, 200 & \raggedleft 75, 150 & \raggedright Number of sequentially fitted trees \tabularnewline
 & Learning rate & \raggedleft 0.02, 0.05 & \raggedleft 0.05 & \raggedright Shrinkage of each tree's contribution \tabularnewline
 & Maximum leaves & \raggedleft 2, 7, 15 & \raggedleft 2, 3, 7 & \raggedright Maximum number of leaves per tree \tabularnewline
 & Maximum depth & \raggedleft 1, 3, 4 & \raggedleft 1, 2, 3 & \raggedright Maximum depth of each tree \tabularnewline
 & Minimum leaf size & \raggedleft 100, 200 & \raggedleft 20, 100, 200, 400, 800 & \raggedright Minimum observations in a leaf \tabularnewline
 & L2 penalty ($\lambda$) & \raggedleft 10, $10^{2}$, $10^{3}$ & \raggedleft 1, 10, $10^{2}$, $10^{3}$, $10^{4}$ & \raggedright L2 penalty on the leaf weights \tabularnewline
 & Feature share & \raggedleft 0.3, 0.5 & \raggedleft 0.3, 0.5 & \raggedright Share of features sampled per tree \tabularnewline
 & Maximum bins & \raggedleft 63 & \raggedleft 63 & \raggedright Histogram bins per feature \tabularnewline
\bottomrule
\end{tabular}
\begin{tablenotes}
\item[] \scriptsize \textit{Notes}: Candidate values for the outcome nuisance $\ell_p(\cdot)$ and the treatment nuisance $m_p(\cdot)$. For every treatment (product), each nuisance is tuned separately by minimising the cross-validated mean squared error over 5 country-disjoint folds. Where a learner varies several hyperparameters, candidates are joint profiles rather than a full Cartesian grid, and each row lists the distinct values across profiles.
\end{tablenotes}
\end{threeparttable}
}
\end{table*}